\documentclass{preprint}

\usepackage{xcolor}
\usepackage{graphicx}
\usepackage{tikz}
\usetikzlibrary{positioning,arrows.meta,fit,shapes.misc}
\usepackage{booktabs}
\usepackage{multirow}
\usepackage{placeins}
\usepackage{rotating}

\makeatletter
\renewcommand*{\@jmlrenddoc}{\clearpage\begingroup\advance\c@page\m@ne\immediate\write\@auxout{\string\newlabel{jmlrend}{{}{\the\c@page}{end}{page.\the\c@page}{}}}\endgroup\global\let\@reprint\@empty}
\makeatother

\newcommand{\xx}[1]{\textcolor{red}{[XXX]}}
\providecommand{\nsig}{$^\ast$}
\IfFileExists{numbers.tex}{

\newcommand{\nOneBandLow}{0.60}
\newcommand{\nOneBandHigh}{1.10}

\newcommand{\nOneRefOneBandLow}{0.55}
\newcommand{\nOneRefOneBandHigh}{0.95}

\newcommand{\nFixIsoAAreaFullAllHigher}{3}
\newcommand{\nFixIsoAAreaFullAllQ}{0.114}

\newcommand{\nFixIsoAAreaConsMidHigher}{10}
\newcommand{\nFixIsoAAreaConsMidQ}{0.002}

\newcommand{\nFixIsoAFalseHigher}{10}
\newcommand{\nFixIsoAFalseQ}{0.002}

\newcommand{\nFixIsoAACCzeroHigher}{0}
\newcommand{\nFixIsoAACCzeroQ}{0.002}

\newcommand{\nFixIsoANRMSEbOneHigher}{0}
\newcommand{\nFixIsoANRMSEbOneQ}{0.002}

\newcommand{\nFixIsoANRMSEbTwoHigher}{10}
\newcommand{\nFixIsoANRMSEbTwoQ}{0.002}

\newcommand{\nFixIsoANRMSEbThreeHigher}{4}
\newcommand{\nFixIsoANRMSEbThreeQ}{0.193}

\newcommand{\nFixIsoBAreaFullAllHigher}{10}
\newcommand{\nFixIsoBAreaFullAllQ}{0.002}

\newcommand{\nFixIsoBAreaConsMidHigher}{7}
\newcommand{\nFixIsoBAreaConsMidQ}{0.075}

\newcommand{\nFixIsoBFalseHigher}{0}
\newcommand{\nFixIsoBFalseQ}{0.002}

\newcommand{\nFixIsoBACCzeroHigher}{10}
\newcommand{\nFixIsoBACCzeroQ}{0.002}

\newcommand{\nFixIsoBNRMSEbOneHigher}{0}
\newcommand{\nFixIsoBNRMSEbOneQ}{0.002}

\newcommand{\nFixIsoBNRMSEbTwoHigher}{0}
\newcommand{\nFixIsoBNRMSEbTwoQ}{0.002}

\newcommand{\nFixIsoBNRMSEbThreeHigher}{0}
\newcommand{\nFixIsoBNRMSEbThreeQ}{0.002}

\newcommand{\nFixIsoAAreaFullWideHigher}{1}
\newcommand{\nFixIsoDfast}{4.26}
\newcommand{\nFixIsoDslow}{0.81}

\newcommand{\nBandLow}{0.30}
\newcommand{\nBandHigh}{0.55}

\newcommand{\nEOneCount}{10}
\newcommand{\nEOneN}{10}

\newcommand{\nAblLLFalseBetter}{10}

\newcommand{\nAblNoiseAreaConsMidBetter}{10}

\newcommand{\nWeightBOne}{0.71}

\newcommand{\nWeightBTwo}{1.61}

\newcommand{\nWeightBThree}{2.75}

\newcommand{\nWeightBZero}{0.62}

\newcommand{\nLAFalseP}{<10^{-30}}

\newcommand{\nProtoLeadSix}{0.06}
\newcommand{\nProtoLeadMax}{0.03}
\newcommand{\nProtoMSMTFalseMax}{0.56}
\newcommand{\nProtoOursFalseMax}{0.25}
\newcommand{\nProtoINRFalseMax}{0.25}
\newcommand{\nProtoEquivAll}{14}
\newcommand{\nProtoEquivNarrow}{9}
\newcommand{\nProtoMSMTAboveFrom}{18}
}{}
\newcommand{\npendDash}{--}
\newcommand{\npendSmallN}{n<6}
\newcommand{\npendZero}{0}
\makeatletter
\newcommand{\nv@ifpending}[3]{%
  \ifcsname #1\endcsname
    \expandafter\ifx\csname #1\endcsname\npendDash \def\nv@next{#2}%
    \else\expandafter\ifx\csname #1\endcsname\npendSmallN \def\nv@next{#2}%
    \else\def\nv@next{#3}\fi\fi
  \else\def\nv@next{#2}\fi
  \nv@next}
\DeclareRobustCommand{\nv}[1]{\nv@ifpending{#1}{\xx{}}{\csname #1\endcsname}}
\DeclareRobustCommand{\nvt}[1]{{\let\nsig\relax\nv{#1}}}
\def\nvm@split#1$\pm$#2\nvm@end{#1\unskip}
\DeclareRobustCommand{\nvm}[1]{\nv@ifpending{#1}{\xx{}}{{\let\nsig\relax\expandafter\expandafter\expandafter\nvm@split\csname #1\endcsname$\pm$\nvm@end}}}
\DeclareRobustCommand{\nvn}[1]{\nv@ifpending{#1}{\xx{}}{\expandafter\ifx\csname #1\endcsname\npendZero\xx{}\else\csname #1\endcsname\fi}}
\DeclareRobustCommand{\nvof}[2]{\nv@ifpending{#2}{\xx{}}{\expandafter\ifx\csname #2\endcsname\npendZero\xx{}\else\nv{#1}\fi}}
\newcommand{\pv@lab}[1]{\if\relax\detokenize{#1}\relax\else#1\space\fi}
\DeclareRobustCommand{\pv}[2][]{\ifcsname #2\endcsname
    \expandafter\ifx\csname #2\endcsname\npendSmallN \pv@lab{#1}$p=$\xx{}%
    \else\expandafter\ifx\csname #2\endcsname\npendDash \pv@lab{#1}$p=$\xx{}\else \pv@lab{#1}$p=\csname #2\endcsname$\fi\fi
  \else \pv@lab{#1}$p=$\xx{}\fi}
\DeclareRobustCommand{\qv}[2][]{\ifcsname #2\endcsname
    \expandafter\ifx\csname #2\endcsname\npendSmallN \pv@lab{#1}$q=$\xx{}%
    \else\expandafter\ifx\csname #2\endcsname\npendDash \pv@lab{#1}$q=$\xx{}\else \pv@lab{#1}$q=\csname #2\endcsname$\fi\fi
  \else \pv@lab{#1}$q=$\xx{}\fi}
\makeatother

\newcommand{\ours}{LobeINR}
\newcommand{\inrcsd}{INR-MSMT-CSD}
\newcommand{\nolobe}{\ours{}\,$-$\,lobe layer}
\newcommand{\oursfixed}{\ours{}\,(fixed)}
\newcommand{\nolobefixed}{\oursfixed{}\,$-$\,lobe layer}

\newcommand{\hcpack}{Data were provided by the Human Connectome Project, WU-Minn Consortium (Principal Investigators: David Van Essen and Kamil Ugurbil; 1U54MH091657) funded by the 16 NIH Institutes and Centers that support the NIH Blueprint for Neuroscience Research; and by the McDonnell Center for Systems Neuroscience at Washington University.}

\title[LobeINR: Explicit Fibers from Sparse Diffusion MRI]{LobeINR: An Implicit Neural Representation\\ with Explicit Fibers from Sparse Diffusion MRI}

\author{\Name{Praitayini Kanakaraj}\quad \Name{Anirudh Rayas}\quad \Name{Felix Wyss}\quad \Name{Shreyas Fadnavis}\\
 \addr Bioscope AI \quad \texttt{firstname.lastname@bioscope.ai}}

\begin{document}

\maketitle

\begin{abstract}
Diffusion MRI maps white-matter fibers from signals along many gradient directions, but short scans may have as few as six directions per shell ($b$-value), too few to separate crossing fibers reliably.
We ask how much of a dense scan's crossing-fiber structure a per-subject model can recover from six directions per shell, and what decides it.
We propose \ours{}, an implicit neural representation with explicit fibers: one continuous fiber orientation distribution function (fODF) field per subject, fitted without training data, with learned shell weighting and a differentiable lobe layer inside the loss that splits each fODF into one lobe per fiber.
We compare it with four baselines on \nvn{nHeldoutN} held-out Human Connectome Project subjects, at six fitted directions on three shells.
Signals are scored on withheld directions, and fODFs, fixels and tractography through one refit by multi-shell, multi-tissue constrained spherical deconvolution (MSMT-CSD).
The main measure is the frontier area of weak second-fiber recall against false fixels (spurious fiber populations), also on a reliable reference of reproducible crossings.
\ours{} had a \nv{nEOneRelPct}\% higher frontier area than the closest neural field, \inrcsd{} (\nEOneCount{} of \nEOneN{} subjects; \pv{nEOneP}), \nv{nETwoRelPct}\% higher for weak 45--60$^\circ$ crossings on the reliable reference (\pv{nETwoP}), and \nv{nEThreeRelPct}\% higher than the same model with fixed shell weighting (\pv{nEThreeP}).
In an ablation, the lobe layer reduced false fixels (\nv{nAblLLFalseDiff} per white-matter voxel, \nAblLLFalseBetter{} of \nvn{nHeldoutN}), and the learned-weighting formulation recovered reliable weak 45--60$^\circ$ crossings (\nv{nAblNoiseAreaConsMidDiff}, \nAblNoiseAreaConsMidBetter{} of \nvn{nHeldoutN}).
On \nvn{nLAN} subjects of the LA5c clinical cohort (one $b=1000$ shell), \ours{} (fixed weighting) had fewer false fixels than two-tissue CSD and \inrcsd{} in \nvn{nLAFalseFewerCSDCount} and \nvn{nLAFalseFewerINRCount} subjects, at slightly lower matched weak recall than CSD.
Explicit fibers reduce false fixels, the learned-weighting formulation recovers weak crossings, and a reliable reference is needed to judge them.
\end{abstract}


\section{Introduction}
\label{sec:intro}

\begin{figure}[t]
\noindent\begin{minipage}[c]{0.62\linewidth}
  \includegraphics[width=\linewidth]{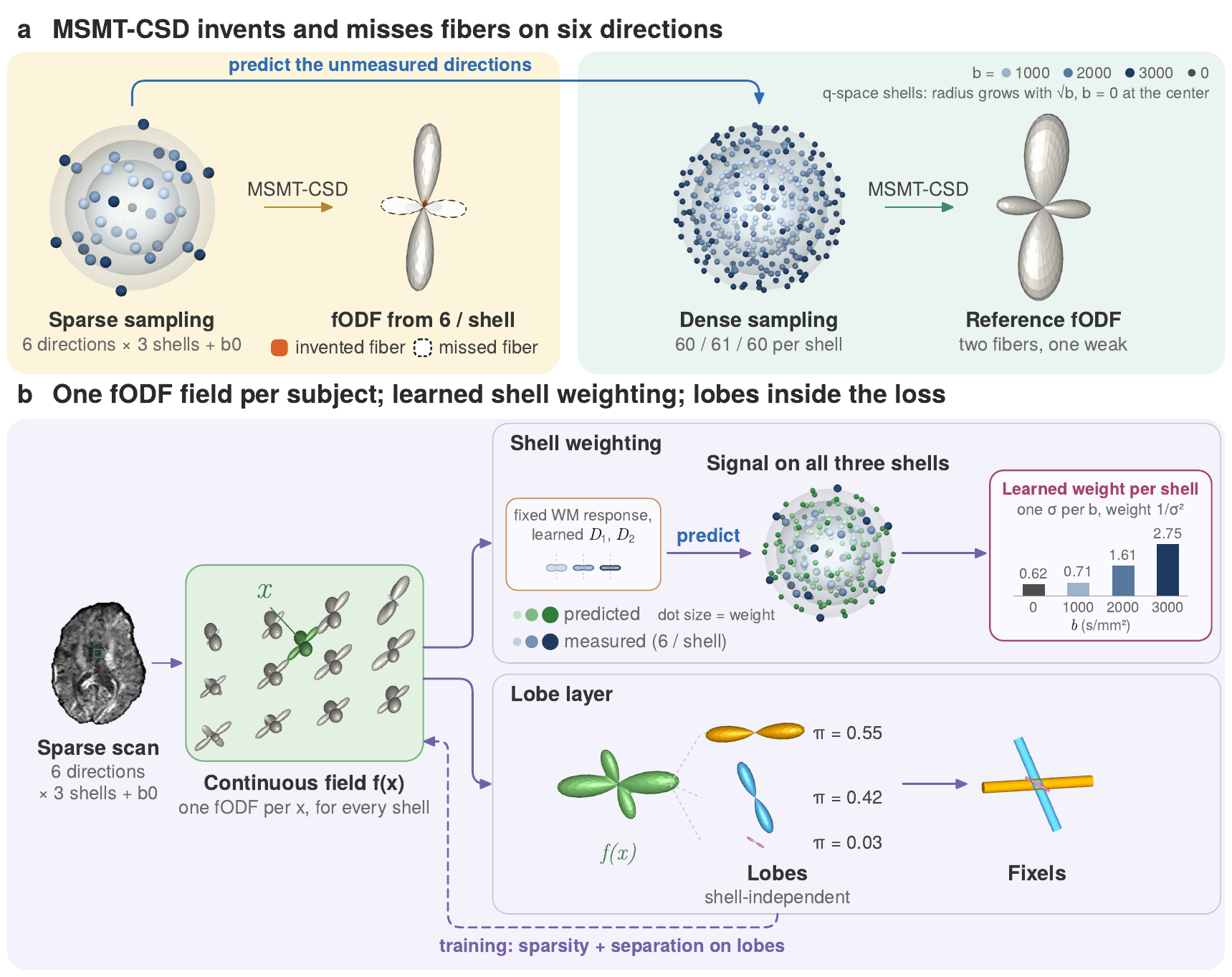}
\end{minipage}\hfill
\begin{minipage}[c]{0.355\linewidth}
  \refstepcounter{figure}\label{fig:teaser}\small\textbf{Figure~\thefigure:} \textbf{Problem and idea.} (a) In one held-out voxel at six directions per shell, MSMT-CSD gives a false fixel (``invented fiber'': unmatched to the dense reference; vermilion) and misses the weak second fiber (``missed fiber'', dashed outline) that the reference finds at dense sampling. (b) We propose \ours{}: one continuous fODF field per subject, with learned shell weighting (bars: subject mean) and a lobe layer that splits each fODF into one lobe per fiber, on which the lobe losses act. From six directions per shell, its predicted dense signal, refit by MSMT-CSD, recovers the missed fiber.
\end{minipage}
\end{figure}

Most white-matter (WM) voxels hold more than one fiber population \cite{jeurissen2013prevalence}.
Constrained spherical deconvolution (CSD) and its multi-shell, multi-tissue form (MSMT-CSD) estimate a fiber orientation distribution function (fODF) with 45 coefficients \cite{tournier2007csd,jeurissen2014msmt}, best fit from 45 or more directions per shell \cite{tournier2013directions}.
Clinical protocols often acquire one $b=1000$\,s/mm$^2$ shell for a tensor fit, and large studies include six-direction shells \cite{hagler2019abcd,zavaliangos2019adni3}, the minimum for a tensor.
In one held-out voxel at six directions per shell (\figureref{fig:teaser}a), MSMT-CSD gives one false fixel (a fixel is one fiber population in a voxel) and misses a weak second fiber found by the full reference; such errors propagate to fixel-based analysis \cite{raffelt2017fba} and tractography.

Supervised \cite{zeng2022fodnet,lyon2023pccnn,bartlett2024sdnet} and generative \cite{nan2025pgdit} angular super-resolution methods need a training population; per-subject implicit neural representations (INRs) fitted to one scan do not \cite{hendriks2023nesh,consagra2024nodf,hendriks2025inrcsd}.
The closest, \inrcsd{}, outputs an fODF and isotropic tissue fractions through a fixed-response forward model.
Like most fODF methods, it extracts fixels in a step after training \cite{smith2013sift,tournier2019mrtrix3}, so its loss never sees the fibers that fixel analysis and tractography use.
In this paper, we ask how much of the crossing-fiber structure of a dense scan a per-subject field can recover from six directions per shell, and what decides it.

To answer this, we propose \ours{} (\figureref{fig:teaser}b), an fODF neural field with explicit fibers.
A differentiable, parameter-free lobe layer decomposes each fODF into lobes, one per fiber; losses on the lobe fractions penalize weak spurious lobes and lobes too close to be separate fibers, so the layer acts as a fiber prior in training and gives each fiber as an output, while the scored output stays an fODF.
As small design choices, \ours{} weights each shell by one learned scale per $b$-value (learned shell weighting; \citealp{kendall2018multitask}), where other fields fix these weights by how they normalize the signal, and it learns the two isotropic diffusivities that MSMT-CSD fixes.
In our ablation, the lobe layer mainly reduces false fixels, while these two choices decide which weak crossings are recovered.

We compare \ours{} with voxel-wise, neural-field and supervised baselines on \nvn{nHeldoutN} held-out Human Connectome Project (HCP) subjects at six directions on each of three shells, a stress test as in PGDiT \cite{nan2025pgdit}, and on one $b=1000$ shell, both in HCP and in the \nvn{nLAN}-subject LA5c clinical cohort \cite{poldrack2016la5c}.
Our contributions are (i) \textbf{a fiber-aware neural field from six directions:} \ours{}, fitted without training data, beats other per-subject neural fields at the signal, scalar, fODF and fixel levels and recovers more weak crossings than every compared method at the same false-fixel rate on held-out data;
(ii) \textbf{an ablation:} the lobe layer reduces false fixels, and the learned-weighting formulation and learned diffusivities recover weak 45--60$^\circ$ crossings that their fixed versions miss;
(iii) \textbf{tractography and a clinical-like shell:} \ours{} gives the highest bundle Dice, and with fixed weighting on one shell it still has a higher weak-crossing frontier area than \inrcsd{} and has fewer false fixels than CSD on a clinical cohort; and
(iv) \textbf{a reliable reference:} since only a third of weak narrow crossings recur in both reference runs, we also score recall against reproduced crossings. Code: \href{https://github.com/praitayini/lobeinr}{\texttt{github.com/praitayini/lobeinr}}.

\section{Related work}
\label{sec:related}
Per-subject neural fields fit signal spherical harmonics (SH; NeSH, \citealp{hendriks2023nesh}), single-shell ODFs (NODF, \citealp{consagra2024nodf}) or an MSMT-CSD fODF (\inrcsd{}, \citealp{hendriks2025inrcsd}); FiberField \cite{saunders2026fiberfield} outputs sticks without an fODF and was tested only on dense data.
Fixels are otherwise segmented from an fODF after fitting \cite{smith2013sift} or by a supervised extractor \cite{karimi2020fascicles}; SDNet and PRISM put fixels in the loss, but SDNet is supervised and PRISM uses fully sampled data \cite{bartlett2024sdnet,abouagour2026prism}; our lobe layer unrolls a tensor-style deflation \cite{schultz2008tensor} inside a self-supervised field (extended review in \appendixref{app:related}).

\section{Method}
\label{sec:method}

\paragraph{Neural fODF field.}
For each subject we fit one network to the sparse scan, with no training population.
A voxel position $\mathbf{x}\in\mathbb{R}^3$ is concatenated with its random Fourier features (\citealp{tancik2020fourier}; $m=5000$ frequencies and scale 4 as in \inrcsd{}; 10\,003 inputs) and passed to a SiLU \cite{elfwing2018silu} multilayer perceptron with four hidden layers of width 1024 (\figureref{fig:arch}a).
It outputs 45 even SH coefficients $c_{lm}(\mathbf{x})$ of the WM fODF ($l_{\max}=8$), two isotropic fractions $f_j(\mathbf{x})\ge0$ (softplus) and a scale $s_0(\mathbf{x}) = 1 + 0.5\tanh(\cdot)$.
The predicted signal on shell $b$ in direction $\mathbf{g}$ is
\begin{equation}\label{eq:signal}
\hat{S}(\mathbf{x},b,\mathbf{g}) = \rho\,s_0(\mathbf{x})\Big[\sum_{j=1}^{2} f_j(\mathbf{x})\,e^{-bD_j} + \sum_{l=0,2,\dots,8}\;\sum_{m=-l}^{l} R_l(b)\,c_{lm}(\mathbf{x})\,Y_{lm}(\mathbf{g})\Big],
\end{equation}
where $R_l(b)$ are the rotational-harmonic coefficients of a fixed WM response, estimated from the $b{=}0$ and training volumes with the Dhollander algorithm \cite{dhollander2016response}, and $\rho$ is its $b{=}0$ signal, so $f_j$ and $c_{lm}$ also carry the voxel's $b{=}0$ signal (\appendixref{app:loss}).
This is the MSMT-CSD forward model \cite{jeurissen2014msmt}, with a learned fast and slow isotropic diffusivity, $D_1$ and $D_2$, in place of fixed cerebrospinal-fluid (CSF) and gray-matter (GM) responses; they are fit parameters, not tissue estimates (\inrcsd{} keeps fixed responses; ablated in \sectionref{sec:ablation}), and one shell keeps only the fast term.

\begin{figure}[t]
\floatconts
  {fig:arch}
  {\caption{\textbf{\ours{}.} (a) A forward model with a fixed WM response and learned diffusivities $D_1, D_2$ turns the network's outputs into the signal; the data loss learns one scale per $b$-value group; the lobe losses act through the lobe layer (dashed). (b) The lobe layer finds up to three Watson lobes per fODF and refines each once.}}
  {\includegraphics[width=\linewidth]{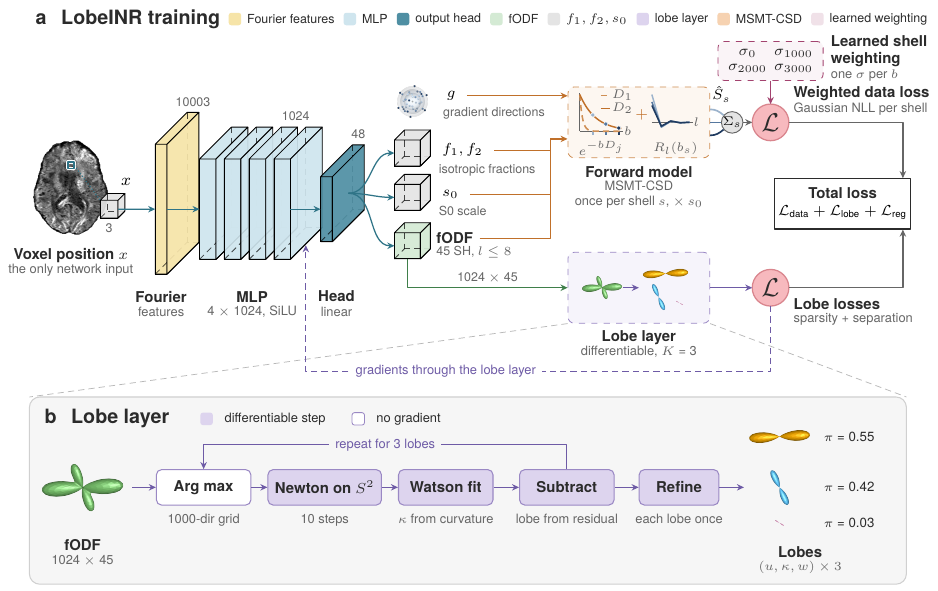}}
\end{figure}

\paragraph{Loss.}
The data loss compares the predicted signal with the measured signal at the training directions of each shell, plus the mean $b{=}0$ signal as one target, both in raw units divided by one global scale (the 99th percentile of the mean $b{=}0$ image), so that no shell is up- or down-weighted by normalization.
We model the residuals of each $b$-value group $s$ ($b{=}0$ and each shell) as Gaussian with its own learned scale $\sigma_s$ \cite{kendall2018multitask}:
\begin{equation}\label{eq:loss}
\mathcal{L}_{\mathrm{data}} = \sum_s w_s\, m_s,\qquad w_s \propto \sigma_s^{-2},\qquad \mathcal{L}_{\sigma} = \sum_s \Big[\log\sigma_s + \frac{m_s}{2\sigma_s^{2}}\Big],
\end{equation}
with $m_s$ the batch mean squared residual of group $s$; $\log\sigma_s$ is fit by maximum likelihood (minimizing $\mathcal{L}_\sigma$ with $m_s$ fixed), and $w_s$ is renormalized at every step so that the weighted data loss equals the unweighted one: only the split between $b$-value groups is learned, not the balance between data and priors.
A soft non-negativity term and a Laplace--Beltrami roughness term \cite{descoteaux2007qball} regularize the fODF (\appendixref{app:loss}).
With fixed shell weighting (\oursfixed{}), the model predicts attenuation ($\rho$ dropped, signal divided by the measured mean $b{=}0$) and each shell counts equally; with these loss scales (\appendixref{app:hyper}), comparing the two tests the whole learned-weighting formulation.
With a single diffusion-weighted shell only the $b{=}0$ term and that shell remain to be weighted, so there we use \oursfixed{} (\sectionref{sec:single}, \sectionref{sec:la5c}).

\paragraph{Differentiable lobe layer.}
The layer (\figureref{fig:arch}b) maps an fODF to up to $K=3$ Watson lobes \cite{watson1965} $\{(\mathbf{u}_k, \kappa_k, w_k)\}$ (direction, concentration, mass) without learnable parameters.
For each lobe it starts at the maximum of the residual on a fixed grid (the only step without gradient), refines the direction by ten unrolled Riemannian Newton steps, reads $\kappa_k$ from the peak curvature, and subtracts the lobe's SH expansion.
A Gauss--Seidel pass (Refine) then re-estimates each lobe on the fODF minus the others (\appendixref{app:lobe}).

\paragraph{Lobe losses.}
On the lobe fractions $\pi_k$, an automatic-relevance-determination (ARD) style log penalty \cite{behrens2007ard} pushes minor lobes to zero unless the data support them, and a separation penalty removes mass from lobes closer than $35^\circ$ (\appendixref{app:loss}); the lobe-loss weights are set by a gradient-norm rule (\appendixref{app:hyper}).
\section{Experiments}
\label{sec:experiments}

\paragraph{Data.}
We use HCP 3T scans with three shells ($b=1000, 2000, 3000$\,s/mm$^2$) \cite{vanessen2013hcp,sotiropoulos2013hcpdiff}.
Each session has three runs: one is the input (run A: 89 directions, 30/29/30 per shell) and the other two are the reference (runs B and C: 181 directions, 60/61/60 per shell), registered to the input and never used in training, so the reference shares no noise with the input.
From run A we keep the $b{=}0$ volumes and six fitted and two validation directions per shell (farthest-point sampling), all preprocessed together; neural fields keep their last epoch.
The single-shell setting keeps the $b{=}0$ volumes and the same six $b=1000$ directions, preprocessed on its own 14 volumes as a clinical scan would be, and is also scored against two-tissue CSD (MSMT-CSD with WM and CSF) on the full $b=1000$ data of runs B and C, the ceiling of a $b=1000$ input.
The input and the reference are preprocessed separately, so no reference data leak into the input, with PreQual v1.0.8 \cite{cai2021prequal} at its defaults: MP-PCA denoising \cite{veraart2016mppca}, intensity prenormalization, topup \cite{andersson2003topup} on all $b{=}0$ volumes including reverse-phase-encoded ones, and eddy with outlier replacement (\citealp{andersson2016eddy,andersson2016repol}; FSL 6.0.7, \citealp{jenkinson2012fsl}), without Gibbs-ringing or bias-field correction.
Models are trained and scored in a \texttt{dwi2mask} mask of the input, with negative intensities set to zero.

\paragraph{Methods compared.}
{\setlength{\emergencystretch}{1em}
We compare voxel-wise MSMT-CSD \cite{jeurissen2014msmt}; two per-subject INRs, NeSH \cite{hendriks2023nesh} and \inrcsd{} \cite{hendriks2025inrcsd}, each with its published code; \ours{}, the same model with fixed shell weighting (\oursfixed{}), and each without the lobe layer (\nolobe{}, \nolobefixed{}), all with the same Dhollander responses (settings in \appendixref{app:hyper}).
We add the supervised SHOREPred \cite{shorepred2026} with its released weights (trained on 80 HCP subjects with other preprocessing), scored on the \nvn{nFullSPN} held-out subjects outside its training split.
In the $b=1000$ setting all methods use two tissues (WM and CSF; MSMT-CSD becomes two-tissue CSD) except \inrcsd{} (WM only, as published), and the lobe-loss weights are re-calibrated by the same gradient-norm rule.\par}

\paragraph{Evaluation.}
Every method predicts the signal at all 89 directions of run A, the fitted ones included (predicted, not copied); signal error is measured on the 65 withheld ones.
We then refit MSMT-CSD with the input responses to each prediction and extract fixels with \texttt{fod2fixel} \cite{smith2013sift,tournier2019mrtrix3} (refit readout), so all methods are read out by one estimator.
We evaluate at five levels, signal (normalized root-mean-square error, NRMSE), scalar maps (fractional anisotropy, FA, and mean diffusivity, MD), fODF, fixels and tractography (whole-brain iFOD2 with anatomical constraints, 2M streamlines, scored by TractSeg bundle Dice and spurious streamlines; all metrics in \appendixref{app:design}).
The main ones are fODF angular correlation (ACC, over $l\ge0$ unless marked $l\ge2$) in WM (reference FA $>0.2$); false fixels per WM voxel against reference \texttt{fod2fixel} fixels (match within $25^\circ$); second-fiber recall within $20^\circ$, for all and weak crossings (second reference fixel's peak amplitude below 0.4 of the first's); and bundle Dice.
Refit fixels use the default \texttt{fod2fixel} peak threshold, 0.1, unless swept.
Because every method trades false fixels against recall through the \texttt{fod2fixel} threshold, we sweep it (11 values, 0.02--0.4) and summarize each subject's curve of weak second-fiber recall against false fixels per WM voxel by its frontier area $\bar{R}=\frac{1}{\phi_2-\phi_1}\int_{\phi_1}^{\phi_2}R(\phi)\,d\phi$, the mean recall $R$ over false-fixel rates $\phi$ from $\phi_1=\nBandLow{}$ to $\phi_2=\nBandHigh{}$ per WM voxel (a partial area under the curve \cite{mcclish1989partial}; band fixed on the development subject).
Weak reference crossings are themselves uncertain: only 32\,$\pm$\,2\% of the weak 45--60$^\circ$ reference crossings (61\,$\pm$\,2\% of weak ones of $60^\circ$ or more) are found again within $20^\circ$ in each of the two reference runs fit separately.
We therefore also score recall against a reliable reference that keeps only these reproduced fixels; false fixels are always counted against the full reference.

\paragraph{Statistics.}
One subject was used for development; we report mean $\pm$ SD over $n=\nvn{nHeldoutN}$ other, held-out subjects ($n=\nvn{nFullSPN}$ for SHOREPred, a separate test family).
Three primary endpoints, all frontier areas on the refit readout, were fixed before the held-out runs reported here were scored: weak recall against \inrcsd{} (E1, full reference), weak 45--60$^\circ$ recall against \inrcsd{} (E2, reliable reference) and weak recall against \oursfixed{} (E3, full reference).
Each uses a paired two-sided exact Wilcoxon signed-rank test, Holm-corrected over the three \cite{holm1979}, and we report in how many subjects \ours{} is higher.
Other comparisons are secondary, with the same test and Benjamini--Hochberg false discovery rate (FDR) correction \cite{benjamini1995fdr} over all baselines and metrics within each evaluation level, reported as $q$; the ablation, fixed diffusivities, $b=1000$ (per reference) and bundles (\appendixref{app:bundles}) are separate families.

\section{Results}
\label{sec:results}

\begin{figure}[!tp]
\floatconts
  {fig:quant}
  {\caption{\textbf{\ours{} is more accurate than the other per-subject fields and recovers more weak crossings within the false-fixel band.} \nvn{nHeldoutN} held-out subjects (SP: SHOREPred, \nvn{nFullSPN}). (a)--(f) One metric per level; arrow: better direction. (g), (h) Frontier area for all weak crossings and for weak 45--60$^\circ$ crossings (reliable reference); (i), (j) the mean curves behind them; shaded: the band; dots: default threshold. Box: median, IQR and 1.5 IQR; white dot: mean. $^\ast$: differs from \ours{} (BH $q<0.05$; INR in g, h: Holm, E1, E2).}}
  {\includegraphics[width=0.86\linewidth]{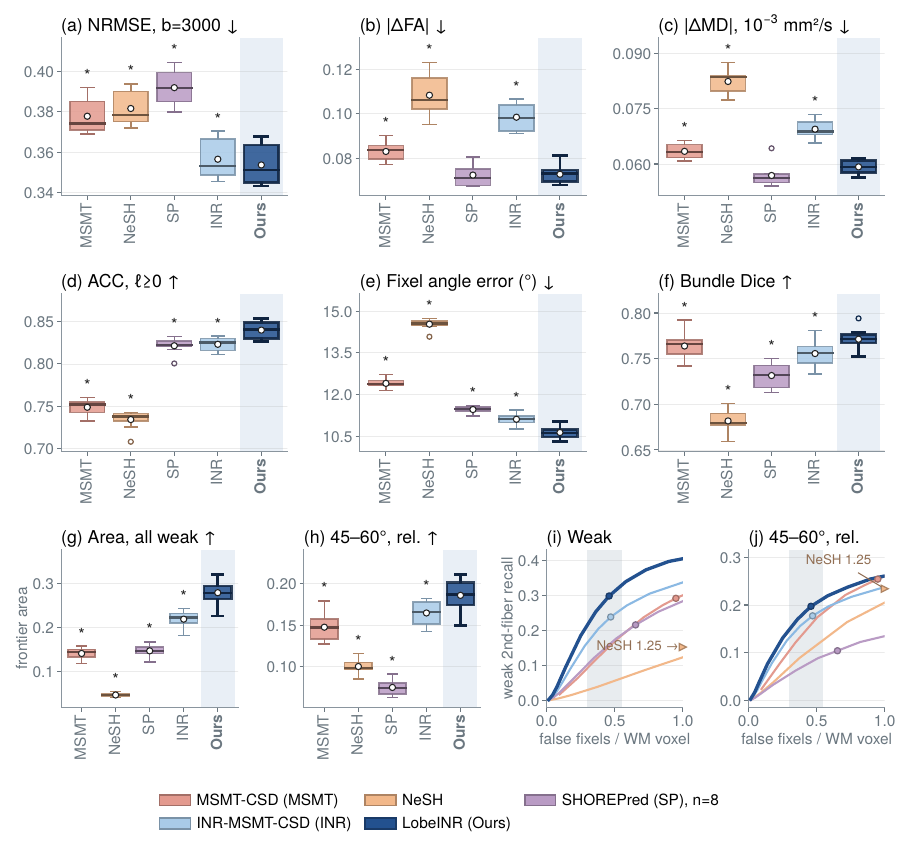}}
\end{figure}

\subsection{Accuracy at each level}
\figureref{fig:quant}a--f shows, over the ten subjects, how each method compares with \ours{} at each level: signal error (NRMSE, \figureref{fig:quant}a), scalar maps (FA and MD error, \figureref{fig:quant}b, c), fODF (ACC, \figureref{fig:quant}d), fixels (angle error, \figureref{fig:quant}e) and bundles (Dice, \figureref{fig:quant}f).
\ours{} was better than MSMT-CSD, NeSH and \inrcsd{} at every level, except at the default threshold in false fixels against \inrcsd{} and weak recall against MSMT-CSD (\sectionref{sec:native}); it did not differ from SHOREPred in FA or MD error, and fixed weighting was better in MD error (\nvm{nLsnFixedMDerr} vs.\ \nvm{nLsnOursMDerr}) and slightly better in ACC (\nvm{nLsnFixedACCzero} vs.\ \nvm{nLsnOursACCzero}) and fixel angle error (\tableref{tab:full}).
\ours{} had the lowest signal error on every shell (NRMSE at $b=3000$: \nvm{nLsnOursNRMSEbThree} vs.\ \nvm{nLsnINRNRMSEbThree} for \inrcsd{}) and higher fODF accuracy than \inrcsd{} (ACC \nvm{nLsnOursACCzero} vs.\ \nvm{nLsnINRACCzero}).
Against these baselines, explicit fibers cost no accuracy; fixed weighting recovered fewer weak crossings.

\subsection{False fixels and the trade-off}
\label{sec:native}
\figureref{fig:quant}g--j shows the trade-off between weak second-fiber recall and false fixels over the threshold sweep: the frontier area of each subject for all weak crossings (\figureref{fig:quant}g) and for weak 45--60$^\circ$ crossings on the reliable reference (\figureref{fig:quant}h), and the curves behind them (\figureref{fig:quant}i, j).
Three trends stand out.
First, \ours{}'s curve lies above \inrcsd{}'s, and its frontier area was higher in all \nvn{nEOneN} subjects: \nvm{nEOneOurs} vs.\ \nvm{nEOneINR} for all weak crossings (\nvt{nEOneRelPct}\% higher, \pv{nEOneP}) and \nvm{nETwoOurs} vs.\ \nvm{nETwoINR} for weak 45--60$^\circ$ crossings (\nvt{nETwoRelPct}\% higher, \pv{nETwoP}).
Second, the learned-weighting formulation raised the area by \nvt{nEThreeRelPct}\% over fixed weighting (\nvm{nEOneOurs} vs.\ \nvm{nEThreeFixed}, \pv{nEThreeP}), while MSMT-CSD and SHOREPred reached only \nvm{nLsnMSMTAreaFullAll} and \nvm{nLsnSPAreaFullAll}.
Third, at the default threshold (dots), \ours{} had \nvm{nLsnOursFalse} false fixels per WM voxel, about as many as \inrcsd{} (\nvm{nLsnINRFalse}) with more weak recall (\nvm{nLsnOursRecWeak} vs.\ \nvm{nLsnINRRecWeak}), and half as many as MSMT-CSD (\nvm{nLsnMSMTFalse}) at similar recall (\nvm{nLsnMSMTRecWeak}).
On one subject, MSMT-CSD needed about \nProtoEquivAll{} directions per shell to match \ours{}'s all-weak frontier area at six (\appendixref{app:protocol}); the gain holds along the whole curve, not only at the default threshold.

\begin{figure}[!tb]
\floatconts
  {fig:qual}
  {\caption{\textbf{In one crossing region, \ours{} has fewer false fixels and recovers more second fibers than \inrcsd{} and MSMT-CSD.} One held-out coronal slice. (a) $|\Delta\mathrm{FA}|$ and (b) V1 angular error; numbers: WM mean; cyan arrows: hotspot. Blue box: $11{\times}11$ window of (c) fODFs and (d) fixels, an example favoring \ours{} more than the brain overall (\appendixref{app:maps}); vermilion: false fixels; dashed white: missed second fibers; numbers: false/missed.}}
  {\includegraphics[width=\linewidth]{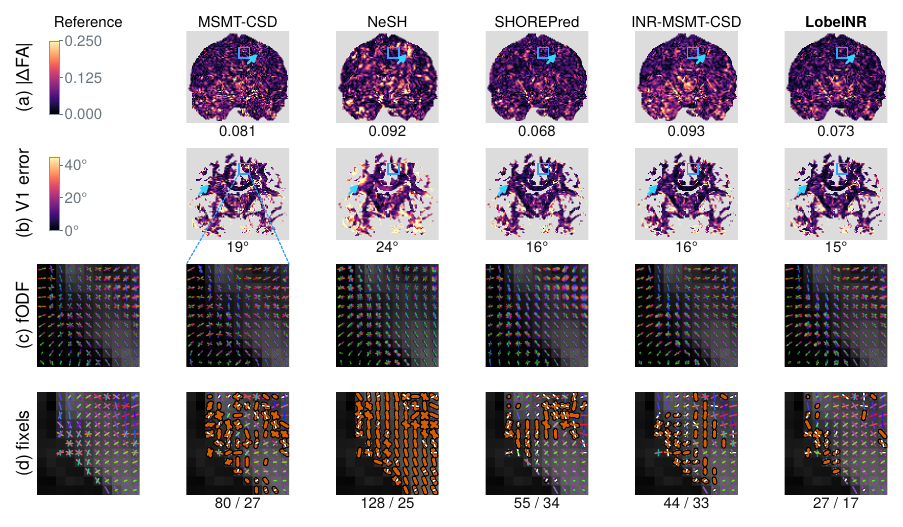}}
\end{figure}

\subsection{Qualitative: maps, fODFs and fixels}
\figureref{fig:qual} shows FA error (a) and V1 error (b) on one slice, and the fODFs (c) and fixels (d) in a window of crossings.
At the hotspot where baselines exceed \ours{} most (cyan arrows; $5{\times}5$ neighborhood), V1 error was $7^\circ$ for \ours{}, $10^\circ$ for \inrcsd{}, $13^\circ$ for MSMT-CSD and $51^\circ$ for NeSH.
In the window (79 crossing voxels), \ours{} had 27 false fixels and 17 missed second fibers, against 44 and 33 for \inrcsd{} and 80 and 27 for MSMT-CSD; \nolobe{} had 27 and 18 (\figureref{fig:maps}).
Here, the gain over \inrcsd{} thus comes from the whole model, not the lobe layer.

\subsection{Sensitivity and ablation}
\label{sec:ablation}
\figureref{fig:ablation} (\appendixref{app:ablation}) removes one part of \ours{} at a time: the lobe layer, learned weighting, or learned $D_1$, $D_2$ (fixed to \inrcsd{}'s CSF and GM responses).
The lobe layer removed \nvt{nAblLLFalseRelPct}\% of false fixels (\nvt{nAblLLFalseDiff} per WM voxel, in \nvn{nAblLLFalseBetter} of \nvn{nEOneN}) and raised the area of crossings of $60^\circ$ or more (\nvt{nAblLLAreaFullWideDiff}, \qv{nAblLLAreaFullWideQ}), but not that of 45--60$^\circ$ crossings (slightly lower on the full reference: \nvt{nAblLLAreaFullMidDiff}, \qv{nAblLLAreaFullMidQ}; reliable: \nvt{nAblLLAreaConsMidDiff}, \qv{nAblLLAreaConsMidQ}).
The learned-weighting formulation raised the area of weak 45--60$^\circ$ crossings on the reliable reference by \nvt{nAblNoiseAreaConsMidDiff} (\nvt{nAblNoiseAreaConsMidRelPct}\%; in \nvn{nAblNoiseAreaConsMidBetter} of \nvn{nEOneN}, \qv{nAblNoiseAreaConsMidQ}) at the cost of \nvt{nAblNoiseFalseDiff} false fixels per WM voxel; its weights rose with $b$ (\nWeightBZero{}, \nWeightBOne{}, \nWeightBTwo{}, \nWeightBThree{} for $b=0$ to 3000).
Fixing $D_1$ and $D_2$ kept the frontier area of all weak crossings (\nvm{nFixIsoAreaFullAll} vs.\ \nvm{nFixIsoOursAreaFullAll}, \qv{nFixIsoAAreaFullAllQ}), still above \inrcsd{} in \nFixIsoBAreaFullAllHigher{} of \nvn{nFixIsoN} subjects, but lowered that of weak 45--60$^\circ$ crossings on the reliable reference (\nvm{nFixIsoAreaConsMid} vs.\ \nvm{nFixIsoOursAreaConsMid}, lower in \nFixIsoAAreaConsMidHigher{} of \nvn{nFixIsoN}) and the false fixels (\nvm{nFixIsoFalse} vs.\ \nvm{nFixIsoOursFalse}).
Together, these results suggest that the lobe layer reduces false fixels and adds wide crossings, while the learned-weighting formulation and, less so, learned diffusivities set which weak narrow crossings are recovered.

\subsection{Clinical-like protocol: one \texorpdfstring{$b=1000$}{b=1000} shell}
\label{sec:single}
\tableref{tab:single1000} and \figureref{fig:single1000} show the same comparison with six directions on one $b=1000$ shell.
With one shell, learned weighting added false fixels (\nvm{nOneLearnedFalse} vs.\ \nvm{nOneOursFalse} per WM voxel), so one shell calls for \oursfixed{}.
\oursfixed{} had fewer false fixels than \inrcsd{} in \nvof{nOneFalseFewerCount}{nOneFalseFewerN} of \nvn{nOneFalseFewerN} subjects (\nvm{nOneOursFalse} vs.\ \nvm{nOneINRFalse}, \qv{nOneFalseP}) and about as many as two-tissue CSD (\nvm{nOneMSMTFalse}), at lower weak recall than \inrcsd{} at the default threshold (\nvm{nOneOursRecWeak} vs.\ \nvm{nOneINRRecWeak}).
Its weak-crossing frontier area was higher than \inrcsd{}'s on both references (three-shell: \nvt{nOneAreaINRDiff}, \qv{nOneAreaINRP}; $b=1000$: \nvt{nOneRefOneAreaINRDiff}, \qv{nOneRefOneAreaINRP}) and higher than two-tissue CSD's on the three-shell reference only (\nvt{nOneAreaMSMTDiff}, \qv{nOneAreaMSMTP}; $b=1000$: \nvt{nOneRefOneAreaMSMTDiff}).
On one shell, \oursfixed{} therefore keeps a better trade-off than \inrcsd{}, mainly through fewer false fixels, and matches two-tissue CSD.

\subsection{Tractography}
\label{sec:tracto}
\figureref{fig:bundles} (\appendixref{app:bundles}) shows bundle Dice by category.
\ours{} raised bundle Dice over \inrcsd{} by \nvt{nLsnINRDiceAllDiff} (\qv{nLsnINRDiceAllQ}; higher mean Dice in \nv{nTrackBundlesOursHigher} of \nv{nTrackBundlesTotal} bundles, significantly higher in \nv{nTrackBundlesSigOursHigher} and lower in none), but not over \nolobe{} (\qv{nLsnOursLLDiceAllQ}); it had fewer spurious streamlines only than MSMT-CSD, NeSH and SHOREPred.
This points to a small tractography gain from the whole model, not the lobe layer.

\subsection{Clinical cohort: LA5c}
\label{sec:la5c}
On \nvn{nLAN} LA5c subjects \cite{poldrack2016la5c} from two scanners (\appendixref{app:la5c}), the input was six directions of one $b=1000$ shell (with $b{=}0$ and two validation directions); each method predicted these and 38 other directions, and the reference was fitted on those 38 measured ones alone.
\figureref{fig:la5c} shows false fixels per subject (a) and patient--control FA effects (b).
\oursfixed{}, with the HCP settings, had the fewest false fixels per WM voxel (\nvt{nLAFalseOurs} vs.\ \nvt{nLAFalseCSD} for two-tissue CSD, hereafter CSD, and \nvt{nLAFalseINR} for \inrcsd{}), and slightly lower weak recall than CSD when matched at CSD's false-fixel rate (reliable reference; \nvt{nLAWeakMatchedOurs} vs.\ \nvt{nLAWeakMatchedCSD}; \pv{nLAWeakMatchedP}).
Adjusted for age, sex and scanner, the schizophrenia--control FA difference kept the reference's sign in \nv{nLASchzSameSignOurs} of \nv{nLARegions} regions for \oursfixed{} and \inrcsd{} (six-direction diffusion tensor imaging, DTI: \nv{nLASchzSameSignDTI} of \nv{nLARegions}); every method attenuated subtle effects, and none was FDR-significant.
The one-shell false-fixel reduction thus carries over to a clinical cohort, while six directions keep the sign but not the size of subtle group effects.

\begin{figure}[!tb]
\floatconts
  {fig:la5c}
  {\caption{\textbf{On a clinical cohort, \oursfixed{} has the fewest false fixels and keeps the sign of the schizophrenia effects.} $n=\nvn{nLAN}$, six $b=1000$ directions; INR: \inrcsd{}. (a) False fixels per WM voxel (Wilcoxon $p\nLAFalseP$ vs.\ CSD and INR). (b) Patient--control FA effect $d$ in JHU regions \cite{mori2008jhu}, adjusted, 95\% CI; filled: $p<0.05$; shaded rows: reference $p<0.05$; $\dagger$: reference $q<0.05$. SCHZ: schizophrenia; BP: bipolar disorder; CC: corpus callosum; ALIC: anterior limb of the internal capsule; ACR: anterior corona radiata.}}
  {\includegraphics[width=\linewidth]{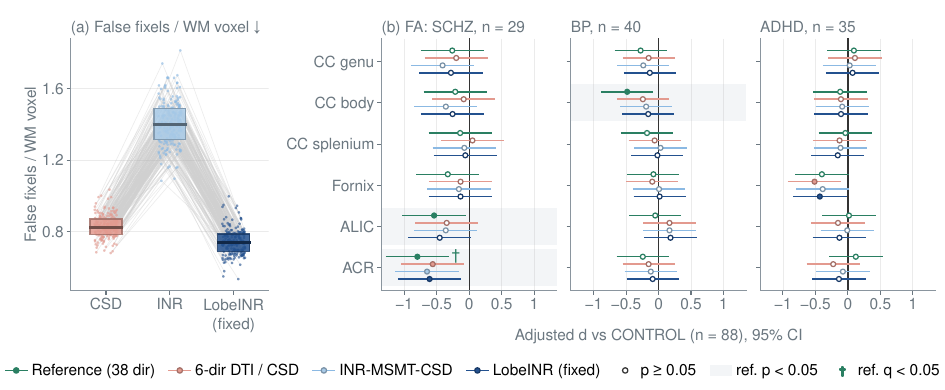}}
\end{figure}

\section{Discussion and conclusion}
\label{sec:discussion}
\typeout{DISC-START-PAGE \thepage\space total=\the\pagetotal}

From six directions per shell, a per-subject field with explicit fibers recovers more of a dense scan's weak crossings than other per-subject fields: the learned-weighting formulation and diffusivities decide which crossings it recovers, the lobe layer how cleanly.
Explicit fibers in the loss reduce false fixels, and sparse methods are best judged against a reliable reference.

\ours{} had a higher frontier area than \inrcsd{} in all \nvn{nHeldoutN} subjects, for both all weak and weak 45--60$^\circ$ crossings (\figureref{fig:quant}g, h); the ablation separates the parts (\figureref{fig:ablation}).
\ours{} and \inrcsd{} had about half the false fixels of MSMT-CSD (\figureref{fig:quant}i), in line with INR-based CSD \cite{hendriks2025inrcsd}, and learned weighting had a higher frontier area than fixed weighting in all \nvn{nHeldoutN} subjects, as in multi-task learning \cite{kendall2018multitask}.

Four limitations qualify these observations.
(1) The reference stands in for the truth, yet only a third of weak 45--60$^\circ$ crossings recur in both reference runs.
(2) At the default threshold \ours{} had about as many false fixels as \inrcsd{}, and the tractography gain was small.
(3) We used one site and one WM response ($n=\nvn{nHeldoutN}$) and set readout cutoffs on one development subject; on one $b=1000$ shell, fixed weighting gave fewer false fixels (\sectionref{sec:single}).
(4) On LA5c, diagnosis is confounded with scanner, age and sex, and matched weak recall was below CSD's.
Future work should test learned weighting in other fields and on more sites.

\penalty0
\typeout{MAINTEXT-END-PAGE \thepage\space total=\the\pagetotal\space goal=\the\pagegoal}

\clearpage
\acks{\hcpack}

\bibliography{refs}

\appendix
\section{Related work, extended}
\label{app:related}
\paragraph{Angular super-resolution.}
Classical methods regularize a per-voxel fit with smooth spherical harmonics \cite{descoteaux2007qball}, sparsity \cite{merlet2013cs}, continuous q-space bases \cite{ozarslan2013mapmri} or Gaussian processes \cite{andersson2015gp}.
Supervised networks denoise a six-direction scan \cite{tian2020deepdti}, map six \cite{kebiri2024neonatal} or 30 or more \cite{zeng2022fodnet,karimi2021fodmlp,bartlett2024sdnet} single-shell DWIs to an fODF, or predict unacquired directions from as few as six on one shell \cite{lyon2022rcnn,lyon2023pccnn} or at arbitrary q-space points \cite{ewert2024discus}; generative models synthesize DWIs from structural scans \cite{ren2021qgan} or sample missing directions \cite{chen2024qid2,nan2025pgdit}. All need a training population, and PGDiT, the only one at six directions on each of three HCP shells (a preprint without released code), reports no fixels.

\paragraph{Neural fields for diffusion MRI.}
NeSH fits signal SH and was less accurate than per-shell SH interpolation at every direction count at $b=1000$ \cite{hendriks2023nesh}, and NODF fits single-shell ODFs with an uncertainty model \cite{consagra2024nodf,dwedari2024nodfhash}.
\inrcsd{} \cite{hendriks2025inrcsd} predicts an MSMT-CSD fODF and tissue fractions through fixed responses, with a single-shell variant tested down to 8 directions of one $b=3000$ shell; related fields fit the Standard Model \cite{hendriks2025sminr} or use population data, as pretrained networks \cite{spears2023fenri,zhu2026dmrif} or a field initialized from a population template \cite{persson2026binr}.
Per-subject fields with a template or population prior target spatial super-resolution of clinical scans \cite{ghandoura2026priorinr,hendriks2026siinr}, not angular upsampling or fixels.
FiberField \cite{saunders2026fiberfield}, closest in goal, outputs one to three sticks per voxel and no fODF, and was tested only on dense data (168--270 directions); we do not claim the first INR with explicit fibers.

\paragraph{Fixel extraction.}
Fixels are usually segmented from an fODF after fitting \cite{smith2013sift}.
A learned extractor is supervised \cite{karimi2020fascicles}; SDNet adds a fixel-classification penalty to a supervised fODF network \cite{bartlett2024sdnet}, and PRISM fits explicit fixels by differentiable analysis-by-synthesis on fully sampled data \cite{abouagour2026prism}.

\section{Loss functions}
\label{app:loss}
\paragraph{Data loss and regularizers.}
For \oursfixed{}, the target is the attenuation $A = S/\bar S_0$, with $\bar S_0(\mathbf{x})$ the voxel's mean $b{=}0$ signal (floored at 50).
Following \inrcsd{}, the squared error is summed over training directions, and the mean $b{=}0$ attenuation $\bar A_0$ is one extra target weighted by the number of directions per shell $\bar N$:
\begin{equation}\label{eq:data}
\mathcal{L}_\mathrm{data} = \frac{1}{|\mathcal{B}|}\sum_{\mathbf{x}\in\mathcal{B}} w(\mathbf{x})\Big[\sum_{s}\sum_{\mathbf{g}\in\mathcal{G}_s}\big(\hat A(\mathbf{x},b_s,\mathbf{g}) - A(\mathbf{x},b_s,\mathbf{g})\big)^2 + \bar N\big(\hat A(\mathbf{x},0) - \bar A_0(\mathbf{x})\big)^2\Big],
\end{equation}
where $\mathcal{B}$ is a batch of voxels and $\mathcal{G}_s$ the training directions on shell $s$.
The voxel weight $w(\mathbf{x})\propto(\bar S_0(\mathbf{x})/P_{99})^2$, normalized to mean one, reproduces the effect of \inrcsd{}'s global intensity scaling ($P_{99}$ is the 99th percentile of $\bar S_0$ in the brain).
In \equationref{eq:signal}, $R_l(b)$ is normalized so that the fODF integral equals the WM signal fraction, so that at $b{=}0$, $\hat{S}=\rho\, s_0[\sqrt{4\pi}\,c_{00}+\sum_j f_j]$. \ours{} uses the same sums on the raw signal $S/P_{99}$ and $\hat S/P_{99}$ (\equationref{eq:signal}; $w(\mathbf{x})=1$), with each shell's sum and the $b{=}0$ term multiplied by its weight $w_s$; as every shell has $\bar N$ training directions, this is $\bar N$ times $\mathcal{L}_\mathrm{data}$ of \equationref{eq:loss}. At the optimum of $\mathcal{L}_\sigma$, $\sigma_s^2=m_s$: $\sigma_s$ is the group's root-mean-square training residual, not an estimate of scanner noise, so $w_s$ up-weights the groups the field fits most closely.
Two regularizers act on the fODF $F_\mathbf{x}(\mathbf{u}) = \sum_{lm} c_{lm}(\mathbf{x})Y_{lm}(\mathbf{u})$.
A soft non-negativity term penalizes amplitudes below a tenth of the mean on a dense sphere $\mathcal{U}$, and a Laplace--Beltrami term penalizes roughness \cite{descoteaux2007qball}:
\begin{equation}\label{eq:reg}
\mathcal{L}_\mathrm{nn} = \frac{1}{|\mathcal{B}|}\sum_{\mathbf{x}}\sum_{\mathbf{u}\in\mathcal{U}}\big[\max\!\big(0,\;0.1\,\bar F_\mathbf{x} - F_\mathbf{x}(\mathbf{u})\big)\big]^2,
\qquad
\mathcal{L}_\mathrm{lap} = \frac{1}{|\mathcal{B}|}\sum_{\mathbf{x}}\sum_{lm}\big(l(l{+}1)\big)^2 c_{lm}(\mathbf{x})^2 .
\end{equation}

\paragraph{Lobe losses.}
Let $\pi_k = w_k/\mathrm{sg}(\sum_j w_j)$ be the lobe fractions, with a stopped-gradient denominator, and $k^\ast$ the dominant lobe.
An ARD-style log penalty \cite{behrens2007ard} pushes minor lobes to zero unless the data support them, and a separation penalty acts on pairs of lobes closer than $\theta=35^\circ$:
\begin{equation}\label{eq:lobe}
\mathcal{L}_\mathrm{ARD} = \Big\langle \sum_{k\ne k^\ast}\log\!\big(1+\pi_k/\epsilon\big)\Big\rangle_{\mathbf{x}},
\qquad
\mathcal{L}_\mathrm{sep} = \Big\langle \sum_{i<j} \min(\pi_i,\pi_j)\,\max\!\Big(0,\frac{|\mathbf{u}_i^\top\mathbf{u}_j|-\cos\theta}{1-\cos\theta}\Big)\Big\rangle_{\mathbf{x}},
\end{equation}
with $\epsilon=0.05$ and $\min(\pi_i,\pi_j)$ the fraction of the smaller lobe.
The full objective is $\mathcal{L} = \mathcal{L}_\mathrm{data} + \lambda_\mathrm{nn}\mathcal{L}_\mathrm{nn} + \lambda_\mathrm{lap}\mathcal{L}_\mathrm{lap} + \lambda_\mathrm{ARD}\mathcal{L}_\mathrm{ARD} + \lambda_\mathrm{sep}\mathcal{L}_\mathrm{sep}$.
The lobe-loss weights are set by a gradient-norm rule (\appendixref{app:hyper}).

\section{Lobe layer details}
\label{app:lobe}
An even order-8 SH function $F$ equals a homogeneous degree-8 polynomial $p(\mathbf{x})$ on $\mathbb{R}^3$, linked to the 45 SH coefficients by a fixed linear map.
Value, Euclidean gradient and Hessian of $p$ are exact.
For a unit vector $\mathbf{u}$ we build a tangent frame $\mathbf{T}=[\mathbf{t}_1,\mathbf{t}_2]$, the Riemannian gradient $\operatorname{grad}p=\mathbf{T}^\top\nabla p$ and the Riemannian Hessian $\mathbf{H}=\mathbf{T}^\top\nabla^2p\,\mathbf{T} - 8p(\mathbf{u})\mathbf{I}$ (Euler's relation for degree 8).
Each ascent step solves $(\mathbf{H}-\mu\mathbf{I})\boldsymbol{\xi}=-\operatorname{grad}p$ with $\mu$ chosen so that $\mathbf{H}-\mu\mathbf{I}$ is negative definite, caps the step length, and retracts $\mathbf{u}\leftarrow(\mathbf{u}+\mathbf{T}\boldsymbol{\xi})/\|\cdot\|$.
The concentration $\kappa$ is read from a precomputed, monotone table of the normalized curvature $-\mathrm{tr}\,\mathbf{H}/(2a)$ ($a$: peak amplitude) of the band-limited Watson function over $\kappa\in[1,200]$, with log-linear interpolation.
In detail, the layer runs greedy deflation on the residual $r_1=F$, in the spirit of rank-$K$ tensor decomposition; for each $k$ it (1) starts at the maximum of $r_k$ on a fixed grid; (2) refines $\mathbf{u}_k$ by ten unrolled, safeguarded Riemannian Newton ascent steps; (3) sets the amplitude $a_k=\max(r_k(\mathbf{u}_k),0)$, reads $\kappa_k$ from the normalized peak curvature, and sets $w_k=a_k/h_{\kappa_k}(1)$, with $h_\kappa$ the unit-mass band-limited Watson profile; and (4) subtracts the lobe's exact SH expansion, $r_{k+1}=r_k-W(\mathbf{u}_k,\kappa_k,w_k)$.
A refinement pass then re-estimates each lobe in turn on $F$ minus the other lobes, $F-\sum_{j\ne k}W(\mathbf{u}_j,\kappa_j,w_j)$, with the latest estimates of the others: one Gauss--Seidel sweep over the $K$ lobes.
In $\mathcal{L}_\mathrm{sep}$ the lobe directions are detached, so the term removes mass from a lobe that is too close rather than pushing the two lobes apart.
With the layer, an epoch of \oursfixed{} takes \nv{nComputeLobeFactor} as long.

\section{Hyperparameters}
\label{app:hyper}
\tableref{tab:hyper} lists the hyperparameters of \ours{} and the tracking settings shared by all methods.
The lobe-loss weights were tuned on the development subject with an earlier data loss, the unweighted mean squared attenuation error over all training volumes, and rescaled by 13.1, the ratio of the mean gradient norms $\|\partial\mathcal{L}_\mathrm{data}/\partial\mathbf{c}\|$ of \equationref{eq:data} and of that loss.
MSMT-CSD fits the WM fODF up to order 8, as \ours{} does. NeSH uses order-2 SH at ten or fewer directions, as in its paper.
A 40-epoch fit of \oursfixed{} takes about \nv{nComputeOursMinutes}\,min on one NVIDIA GB10 GPU (\nolobefixed{}: 12\,min).
\begin{table}[!htbp]
\floatconts
  {tab:hyper}
  {\caption{Hyperparameters of \ours{}, fixed on the development subject, and the tracking settings shared by all methods, which follow \citet{hendriks2025inrcsd} with anatomical constraints \cite{smith2012act} (\appendixref{app:design}); \oursfixed{} differs in its data loss (\appendixref{app:loss}) and in the loss scales of the shell-weighting row.}}
  {\footnotesize\setlength{\tabcolsep}{4pt}
  \begin{tabular}{lp{0.72\linewidth}}
  \toprule
  Fourier features & $m=5000$, scale 4, fixed \\
  MLP & 4 hidden layers $\times$ 1024, SiLU \\
  Outputs & 45 SH (order 8), 2 isotropic (softplus), $s_0=1+0.5\tanh$ \\
  Forward model & fixed Dhollander WM response; isotropic diffusivities $D_1, D_2$ learned \\
  Training & 40 epochs, one-cycle, peak LR $3\times10^{-4}$, batch 2048 voxels, grad.\ clip 1 \\
  Shell weighting & one $\log\sigma_s$ per $b$-value group ($b{=}0$ and each shell), initialized from the first batch's RMS residual and fit by its own Adam optimizer (learning rate $10^{-2}$); $w_s\propto\sigma_s^{-2}$, renormalized every step, detached from the network's gradient and computed after the previous step; the $b{=}0$ group keeps its factor $\bar N$ (\appendixref{app:loss}); regularizer and lobe-loss weights and the gradient clip as for \oursfixed{}, times the ratio of the raw-unit to attenuation-unit data scales \\
  Regularizers & $\lambda_\mathrm{nn}=1$ (threshold $0.1\bar F$), $\lambda_\mathrm{lap}=10^{-6}$ \\
  Lobe layer & $K=3$, 10 Newton steps, 1 refinement pass, 1024 voxels per batch \\
  Lobe losses & $\lambda_\mathrm{ARD}=1.31\times10^{-4}$ ($\epsilon=0.05$), $\lambda_\mathrm{sep}=1.31\times10^{-2}$ ($\theta=35^\circ$) \\
  Tracking (all methods) & iFOD2 with ACT (5TT from FSL, \texttt{5ttgen fsl}) and backtracking, seeded at the GM--WM interface; 2M streamlines, length 40--250\,mm; other settings MRtrix3 defaults (cutoff 0.05 with ACT, $45^\circ$); fODF scaled to reference median $l{=}0$; one tractogram per fODF, reference tracked identically; FBC on one random draw of 20{,}000 streamlines, threshold 0.125 \\
  \bottomrule
  \end{tabular}}
\end{table}

\section{Study design}
\label{app:design}
\figureref{fig:design} summarizes the data splits, references and evaluation levels.
\begin{figure}[!htbp]
\floatconts
  {fig:design}
  {\caption{\textbf{Every method sees the same sparse, separately preprocessed scan. Its predicted signal is scored directly on withheld volumes, and its fibers through one refit against independent dense runs.} Run A is cut to six fitted and two validation directions per shell plus six $b{=}0$ volumes, and only these are preprocessed (PreQual); its other 65 volumes are withheld. Every method predicts all 89 directions of run A. Level 1 compares the prediction directly with the 65 withheld volumes (NRMSE, SSIM). Levels 2--5 use the reference from runs B and C (181 directions, preprocessed separately): FA and MD come from a tensor fit of the prediction, and GM/CSF fractions, fODFs, fixels and tracts from one MSMT-CSD refit of the prediction. Reliable reference: fixels found again on run B alone and on run C alone. Single shell: $b{=}0$ and $b{=}1000$, two tissues.}}
  {\includegraphics[width=\linewidth]{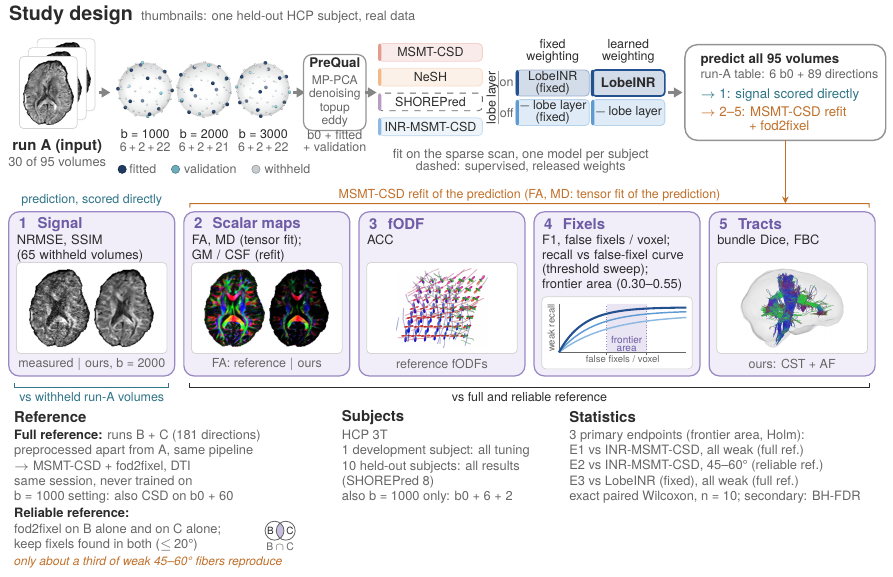}}
\end{figure}
\paragraph{Metrics.}
\emph{Signal}: NRMSE and structural similarity (SSIM) on withheld directions per shell. The withheld volumes are not denoised or eddy-corrected; each is resampled once (cubic B-spline) with the input's rigid motion and topup field (with Jacobian modulation), and prediction and measurement are both divided by the input's mean $b{=}0$ signal (floored at 50) before scoring.
\emph{Scalar maps}: FA and MD error against full-data tensor fits, and GM/CSF fraction error against full-data MSMT-CSD.
\emph{fODF}: ACC over $l\ge0$ and $l\ge2$ in WM (reference FA $>0.2$).
\emph{Fixels}: F1, false fixels per WM voxel, angular error and apparent fiber density (AFD) error \cite{raffelt2012afd} against reference \texttt{fod2fixel} fixels \cite{smith2013sift} matched within $25^\circ$, and second-fiber recall in reference crossings (second lobe within $20^\circ$), for all and for weak crossings (second reference fixel's peak amplitude below 0.4 of the first's); scoring keeps every fixel of a voxel. Fixels are matched greedily one to one, and false fixels are the method fixels left unmatched.
\emph{Frontier area}: each subject's curve is sorted by false-fixel rate and interpolated linearly over the band, holding its end value where the curve does not span it.
\emph{Tractography}: whole-brain tractography follows \inrcsd{} \cite{hendriks2025inrcsd}: iFOD2 \cite{tournier2010ifod2}, 2M streamlines seeded at the GM--WM interface, here with anatomically constrained tracking and backtracking \cite{smith2012act}; streamline length from 40\,mm \cite{wasserthal2018tractseg} to 250\,mm \cite{yu2024t1tract}; other settings are MRtrix3 defaults \cite{tournier2019mrtrix3} (all settings in \tableref{tab:hyper}). Metrics are bundle Dice between binarized streamline-density maps of the streamlines assigned to each reference TractSeg bundle \cite{wasserthal2018tractseg}, method against reference (a bundle with fewer than 10 streamlines scores 0), and the share of spurious streamlines by fiber-to-bundle coherence (FBC) \cite{portegies2015fbc,garyfallidis2014dipy}.
\paragraph{NODF.}
We also ran NODF \cite{consagra2024nodf} with its published code and per-subject prior selection (10 search trials on a central 7-slice slab instead of 20 on the whole brain; final fit on the whole brain). It was validated at ten or more directions per shell; at six, its prior selection on held-out voxels cannot penalize angular overfitting, since these voxels share the same six directions, and its fits were poor (NRMSE at $b=3000$ \nvm{nLsnNODFNRMSEbThree}, ACC \nvm{nLsnNODFACCzero}, bundle Dice \nvm{nLsnNODFDiceAll}), so we omit it from the figures and tables; it remains in the FDR correction.

\section{Maps and two false-fixel regions}
\label{app:maps}
\begin{figure}[p]
\floatconts
  {fig:maps}
  {\caption{\textbf{False-fixel differences vary across the brain: the window of \figureref{fig:qual} favors \ours{}, the worst region favors \inrcsd{}.} Subject and slice of \figureref{fig:qual}. Top: a withheld $b=3000$ direction, FA and $|\Delta\mathrm{MD}|$ ($10^{-3}$\,mm$^2$/s; number: WM mean); blue box: the window of \figureref{fig:qual}. Bottom: \ours{} minus \inrcsd{} false fixels per WM voxel (blue: \ours{} fewer), with zooms on that window and on the worst $7{\times}7$ patch; fODFs over $1-$ACC; vermilion: false fixels; dashed white: missed second fibers; numbers: false / missed.}}
  {\includegraphics[width=0.87\linewidth]{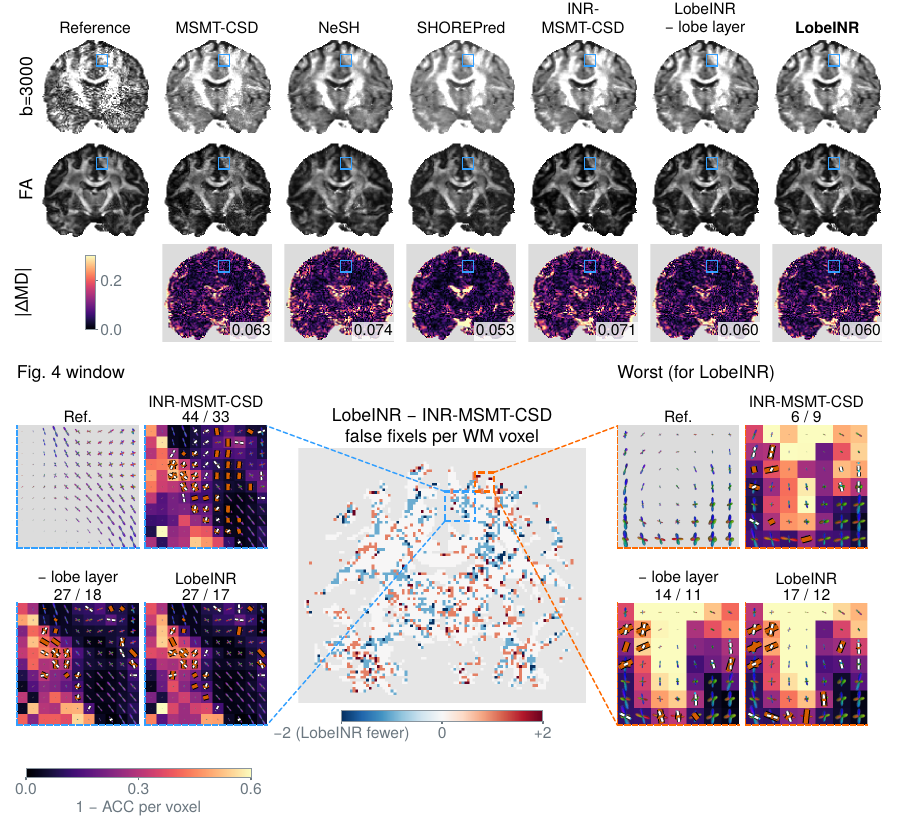}}
\end{figure}
\figureref{fig:maps} shows the withheld signal, FA and MD error of every method (top) and where \ours{} has fewer or more false fixels than \inrcsd{} (bottom).
The difference map is mixed: in the window of \figureref{fig:qual} \ours{} has fewer false fixels and missed second fibers than \inrcsd{}, in the worst region more; in both zooms \nolobe{} is close to \ours{}.
This suggests that the advantage of \ours{} is an average over the brain, not uniform, and that in these regions it does not come from the lobe layer.

\section{Ablation}
\label{app:ablation}
\begin{figure}[!tb]
\floatconts
  {fig:ablation}
  {\caption{\textbf{The lobe layer reduces false fixels; the learned-weighting formulation and, less so, learned diffusivities recover weak 45--60$^\circ$ crossings.} $n=\nvn{nHeldoutN}$. (a) Weak 45--60$^\circ$ recall vs.\ false fixels per WM voxel over the threshold, reliable reference, subject mean; dots: default threshold; shaded: the band. (b) Mean paired change from each component (\ours{} minus the variant without it) and subjects better; frontier areas over the band, 45--60$^\circ$ on the reliable reference, the others on the full reference; blue/orange: better/worse in at least 9 of 10 subjects.}}
  {\includegraphics[width=\linewidth]{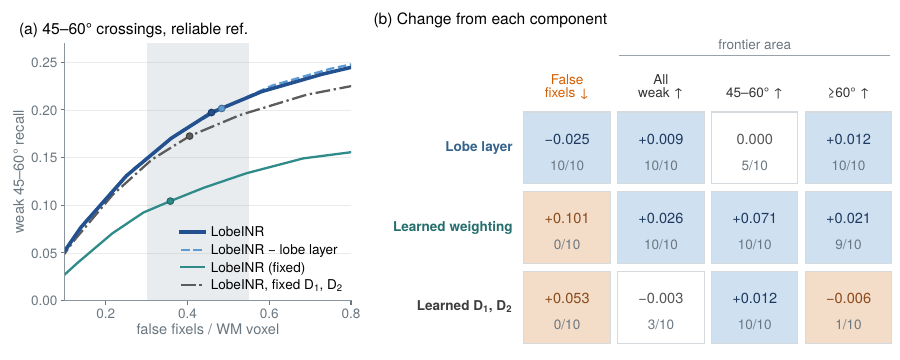}}
\end{figure}
\figureref{fig:ablation} shows the held-out ablation (\sectionref{sec:ablation}), and \tableref{tab:fixiso} compares fixed and learned diffusivities on the main metrics.
The ablation separates three effects.
First, the lobe layer lowered false fixels (\nvt{nAblLLFalseDiff} per WM voxel) and raised the area of wide crossings, but not that of 45--60$^\circ$ crossings (\figureref{fig:ablation}b).
Second, the learned-weighting formulation raised every weak-crossing area, most for 45--60$^\circ$ crossings on the reliable reference (\nvt{nAblNoiseAreaConsMidDiff}).
Third, learned diffusivities raised that area by \nvt{nFixIsoAAreaConsMidDiff} (\qv{nFixIsoAAreaConsMidQ}) at the cost of \nvt{nFixIsoAFalseDiff} false fixels per WM voxel; they left the area of all weak crossings unchanged (\nvt{nFixIsoAAreaFullAllDiff}, \qv{nFixIsoAAreaFullAllQ}) and slightly lowered that of wide crossings (\nvt{nFixIsoAAreaFullWideDiff}; higher in \nFixIsoAAreaFullWideHigher{} of \nvn{nHeldoutN} subjects).
With fixed diffusivities, \ours{} still exceeded \inrcsd{} on all weak crossings (\nvt{nFixIsoBAreaFullAllDiff}, \qv{nFixIsoBAreaFullAllQ}) but not significantly on weak 45--60$^\circ$ crossings (\nvt{nFixIsoBAreaConsMidDiff}, \qv{nFixIsoBAreaConsMidQ}).
Overall, the gain over \inrcsd{} on all weak crossings does not depend on learned diffusivities, while about half of the 45--60$^\circ$ gain does.
\begin{table}[!htbp]
\floatconts
  {tab:fixiso}
  {\caption{\textbf{Fixing the diffusivities keeps the all-weak frontier area and lowers false fixels, but loses about half of the 45--60$^\circ$ gain over \inrcsd{}.} $n=\nvn{nFixIsoN}$, mean. Fixed $D$: \ours{} with the CSF and GM responses of \inrcsd{} (learned: $D_1=\nFixIsoDfast{}$ and $D_2=\nFixIsoDslow{}$, in $10^{-3}$\,mm$^2$/s). $k$: subjects where the first is higher; $q$: BH over these 14 paired exact Wilcoxon tests.}}
  {\footnotesize\setlength{\tabcolsep}{3pt}\resizebox{\linewidth}{!}{%
  \begin{tabular}{lccccc}
  \toprule
  & \ours{} & Fixed $D$ & \inrcsd{} & \ours{} $-$ Fixed $D$ ($k$; $q$) & Fixed $D$ $-$ \inrcsd{} ($k$; $q$) \\
  \midrule
  Frontier area, all weak, full ref. & \nvm{nFixIsoOursAreaFullAll} & \nvm{nFixIsoAreaFullAll} & \nvm{nFixIsoINRAreaFullAll} & \nvm{nFixIsoAAreaFullAllDiff} (\nFixIsoAAreaFullAllHigher{}; \nFixIsoAAreaFullAllQ{}) & \nvm{nFixIsoBAreaFullAllDiff} (\nFixIsoBAreaFullAllHigher{}; \nFixIsoBAreaFullAllQ{}) \\
  Frontier area, 45--60$^\circ$, reliable ref. & \nvm{nFixIsoOursAreaConsMid} & \nvm{nFixIsoAreaConsMid} & \nvm{nFixIsoINRAreaConsMid} & \nvm{nFixIsoAAreaConsMidDiff} (\nFixIsoAAreaConsMidHigher{}; \nFixIsoAAreaConsMidQ{}) & \nvm{nFixIsoBAreaConsMidDiff} (\nFixIsoBAreaConsMidHigher{}; \nFixIsoBAreaConsMidQ{}) \\
  False fixels / WM voxel $\downarrow$ & \nvm{nFixIsoOursFalse} & \nvm{nFixIsoFalse} & \nvm{nFixIsoINRFalse} & \nvm{nFixIsoAFalseDiff} (\nFixIsoAFalseHigher{}; \nFixIsoAFalseQ{}) & \nvm{nFixIsoBFalseDiff} (\nFixIsoBFalseHigher{}; \nFixIsoBFalseQ{}) \\
  ACC, $l\ge0$ & \nvm{nFixIsoOursACCzero} & \nvm{nFixIsoACCzero} & \nvm{nFixIsoINRACCzero} & \nvm{nFixIsoAACCzeroDiff} (\nFixIsoAACCzeroHigher{}; \nFixIsoAACCzeroQ{}) & \nvm{nFixIsoBACCzeroDiff} (\nFixIsoBACCzeroHigher{}; \nFixIsoBACCzeroQ{}) \\
  NRMSE $b{=}1000$ $\downarrow$ & \nvm{nFixIsoOursNRMSEbOne} & \nvm{nFixIsoNRMSEbOne} & \nvm{nFixIsoINRNRMSEbOne} & \nvm{nFixIsoANRMSEbOneDiff} (\nFixIsoANRMSEbOneHigher{}; \nFixIsoANRMSEbOneQ{}) & \nvm{nFixIsoBNRMSEbOneDiff} (\nFixIsoBNRMSEbOneHigher{}; \nFixIsoBNRMSEbOneQ{}) \\
  NRMSE $b{=}2000$ $\downarrow$ & \nvm{nFixIsoOursNRMSEbTwo} & \nvm{nFixIsoNRMSEbTwo} & \nvm{nFixIsoINRNRMSEbTwo} & \nvm{nFixIsoANRMSEbTwoDiff} (\nFixIsoANRMSEbTwoHigher{}; \nFixIsoANRMSEbTwoQ{}) & \nvm{nFixIsoBNRMSEbTwoDiff} (\nFixIsoBNRMSEbTwoHigher{}; \nFixIsoBNRMSEbTwoQ{}) \\
  NRMSE $b{=}3000$ $\downarrow$ & \nvm{nFixIsoOursNRMSEbThree} & \nvm{nFixIsoNRMSEbThree} & \nvm{nFixIsoINRNRMSEbThree} & \nvm{nFixIsoANRMSEbThreeDiff} (\nFixIsoANRMSEbThreeHigher{}; \nFixIsoANRMSEbThreeQ{}) & \nvm{nFixIsoBNRMSEbThreeDiff} (\nFixIsoBNRMSEbThreeHigher{}; \nFixIsoBNRMSEbThreeQ{}) \\
  \bottomrule
  \end{tabular}}}
\end{table}

\section{Single shell, \texorpdfstring{$b=1000$}{b=1000}}
\label{app:single}
\begin{figure}[!htbp]
  \begin{minipage}[c]{0.55\linewidth}
    \centering
    \includegraphics[width=\linewidth]{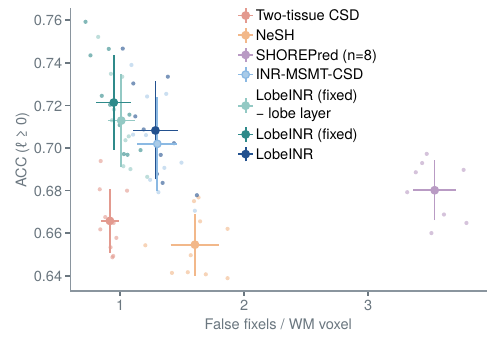}
  \end{minipage}\hfill
  \begin{minipage}[c]{0.42\linewidth}
    \caption{\raggedright\textbf{On one shell, \oursfixed{} has the highest ACC, with about as many false fixels as two-tissue CSD and far fewer than \inrcsd{}.} Single shell $b=1000$, held-out subjects: ACC ($l\ge0$) vs.\ false fixels per WM voxel; small points: subjects; large: mean $\pm$ SD (SHOREPred: $n=\nvn{nOneSPN}$).}
    \label{fig:single1000}
  \end{minipage}
\end{figure}

\figureref{fig:single1000} plots ACC against false fixels per WM voxel for every subject on one $b=1000$ shell, and \tableref{tab:single1000} lists all metrics; \oursfixed{} is the one-shell model (\sectionref{sec:single}) and \ours{} is shown for comparison.
\oursfixed{} had the highest ACC (\nvm{nOneOursACCzero}; \inrcsd{} \nvm{nOneINRACCzero}, two-tissue CSD \nvm{nOneMSMTACCzero}).
It had about as many false fixels as two-tissue CSD (\nvm{nOneOursFalse} vs.\ \nvm{nOneMSMTFalse} per WM voxel) and far fewer than \inrcsd{} (\nvm{nOneINRFalse}).
Its frontier area of all weak crossings (over \nOneBandLow{}--\nOneBandHigh{} false fixels per WM voxel) was \nvm{nOneOursAreaAll}, against \nvm{nOneINRAreaAll} for \inrcsd{} and \nvm{nOneMSMTAreaAll} for two-tissue CSD; on the $b=1000$ reference it was \nvm{nOneRefOneOursAreaAll}, \nvm{nOneRefOneINRAreaAll} and \nvm{nOneRefOneMSMTAreaAll} (over \nOneRefOneBandLow{}--\nOneRefOneBandHigh{}).
Signal NRMSE on withheld $b=1000$ directions was \nvm{nOneOursNRMSEbOne} for \oursfixed{}, between \inrcsd{} (\nvm{nOneINRNRMSEbOne}) and two-tissue CSD (\nvm{nOneMSMTNRMSEbOne}).
With one shell, fixed weighting thus gives the best fODFs at a false-fixel rate close to that of two-tissue CSD.
\begin{table}[!htbp]
\floatconts
  {tab:single1000}
  {\caption{\textbf{On one shell, \oursfixed{} has far fewer false fixels than \inrcsd{} and about as many as two-tissue CSD.} Six $b=1000$ directions, two tissues, $n=\nvn{nOneN}$ (SHOREPred: $n=\nvn{nOneSPN}$), mean $\pm$ SD, against the three-shell reference (top) and two-tissue CSD on the full $b=1000$ reference runs (bottom); recall at threshold 0.1. $^\ast$: differs from \oursfixed{}, BH $q<0.05$ over fixel metrics per reference (SHOREPred: own family, ACC included; \ours{} not tested). $^\dagger$: supervised.}}
  {\footnotesize\setlength{\tabcolsep}{3pt}\resizebox{\linewidth}{!}{%
  \begin{tabular}{lccccc}
  \toprule
  Method & ACC $l\ge0$ & F1 & False/WM vox $\downarrow$ & Weak recall & Ang.\ err.\ ($^\circ$) $\downarrow$ \\
  \midrule
  \multicolumn{6}{l}{\emph{Three-shell reference}} \\
  Two-tissue CSD & \nv{nOneMSMTACCzero} & \nv{nOneMSMTFone} & \nv{nOneMSMTFalse} & \nv{nOneMSMTRecWeak} & \nv{nOneMSMTAngErr} \\
  NeSH & \nv{nOneNeSHACCzero} & \nv{nOneNeSHFone} & \nv{nOneNeSHFalse} & \nv{nOneNeSHRecWeak} & \nv{nOneNeSHAngErr} \\
  SHOREPred$^\dagger$ ($n=\nvn{nOneSPN}$) & \nv{nOneSPACCzero} & \nv{nOneSPFone} & \nv{nOneSPFalse} & \nv{nOneSPRecWeak} & \nv{nOneSPAngErr} \\
  \inrcsd{} & \nv{nOneINRACCzero} & \nv{nOneINRFone} & \nv{nOneINRFalse} & \nv{nOneINRRecWeak} & \nv{nOneINRAngErr} \\
  \nolobefixed{} & \nv{nOneNoLobeACCzero} & \nv{nOneNoLobeFone} & \nv{nOneNoLobeFalse} & \nv{nOneNoLobeRecWeak} & \nv{nOneNoLobeAngErr} \\
  \oursfixed{} & \nv{nOneOursACCzero} & \nv{nOneOursFone} & \nv{nOneOursFalse} & \nv{nOneOursRecWeak} & \nv{nOneOursAngErr} \\
  \ours{} & \nv{nOneLearnedACCzero} & \nv{nOneLearnedFone} & \nv{nOneLearnedFalse} & \nv{nOneLearnedRecWeak} & \nv{nOneLearnedAngErr} \\
  \midrule
  \multicolumn{6}{l}{\emph{$b=1000$ reference}} \\
  Two-tissue CSD & \nv{nOneRefOneMSMTACCzero} & \nv{nOneRefOneMSMTFone} & \nv{nOneRefOneMSMTFalse} & \nv{nOneRefOneMSMTRecWeak} & \nv{nOneRefOneMSMTAngErr} \\
  NeSH & \nv{nOneRefOneNeSHACCzero} & \nv{nOneRefOneNeSHFone} & \nv{nOneRefOneNeSHFalse} & \nv{nOneRefOneNeSHRecWeak} & \nv{nOneRefOneNeSHAngErr} \\
  SHOREPred$^\dagger$ ($n=\nvn{nOneRefOneSPN}$) & \nv{nOneRefOneSPACCzero} & \nv{nOneRefOneSPFone} & \nv{nOneRefOneSPFalse} & \nv{nOneRefOneSPRecWeak} & \nv{nOneRefOneSPAngErr} \\
  \inrcsd{} & \nv{nOneRefOneINRACCzero} & \nv{nOneRefOneINRFone} & \nv{nOneRefOneINRFalse} & \nv{nOneRefOneINRRecWeak} & \nv{nOneRefOneINRAngErr} \\
  \nolobefixed{} & \nv{nOneRefOneNoLobeACCzero} & \nv{nOneRefOneNoLobeFone} & \nv{nOneRefOneNoLobeFalse} & \nv{nOneRefOneNoLobeRecWeak} & \nv{nOneRefOneNoLobeAngErr} \\
  \oursfixed{} & \nv{nOneRefOneOursACCzero} & \nv{nOneRefOneOursFone} & \nv{nOneRefOneOursFalse} & \nv{nOneRefOneOursRecWeak} & \nv{nOneRefOneOursAngErr} \\
  \ours{} & \nv{nOneRefOneLearnedACCzero} & \nv{nOneRefOneLearnedFone} & \nv{nOneRefOneLearnedFalse} & \nv{nOneRefOneLearnedRecWeak} & \nv{nOneRefOneLearnedAngErr} \\
  \bottomrule
  \end{tabular}}}
\end{table}

\section{More directions per shell}
\label{app:protocol}
To see how many directions MSMT-CSD needs to match six, we repeated the experiment on the held-out subject of \figureref{fig:qual} with 6, 9, 12, 18, 24 and 30 fitted directions per shell (two validation directions per shell at 6 to 24; at 30, all 89 diffusion-weighted volumes are fitted, with none for validation or withheld).
\ours{} and \inrcsd{} were retrained at each count, \ours{} with lobe-loss weights re-calibrated by the gradient-norm rule (\appendixref{app:hyper}), and MSMT-CSD (lmax 8 and 4) was fit to the same volumes; scoring is as in \sectionref{sec:experiments} (\figureref{fig:protocol}).
Three trends stand out.
First, on the weak-crossing frontier area \ours{} stayed above both baselines at every count, its lead over \inrcsd{} shrinking from \nProtoLeadSix{} at six to \nProtoLeadMax{} at 30.
Second, MSMT-CSD lmax 8 kept more false fixels than either field at every count (at 30: \nProtoMSMTFalseMax{} vs.\ \nProtoOursFalseMax{} and \nProtoINRFalseMax{} per WM voxel), and lmax 4 had the fewest false fixels but found almost no 45--60$^\circ$ crossings.
Third, for weak 45--60$^\circ$ crossings MSMT-CSD reached the area of \ours{} at six from about \nProtoEquivNarrow{} directions (\figureref{fig:protocol}b, e) and exceeded \ours{} at the same count from \nProtoMSMTAboveFrom{} on.
These results suggest that six directions with \ours{} are worth about \nProtoEquivAll{} per shell with MSMT-CSD for weak crossings overall, but only about \nProtoEquivNarrow{} for narrow ones.
\begin{figure}[!htbp]
\floatconts
  {fig:protocol}
  {\caption{\textbf{\ours{} stays ahead of \inrcsd{} and MSMT-CSD on all weak crossings at every direction count, with a shrinking lead.} Held-out subject of \figureref{fig:qual}; \ours{} and \inrcsd{} retrained at every count; MSMT-CSD with lmax 8 and 4. N (dotted): count at which MSMT-CSD lmax 8 matches \ours{} at six. NRMSE uses each count's own withheld volumes (none at 30).}}
  {\includegraphics[width=0.97\linewidth]{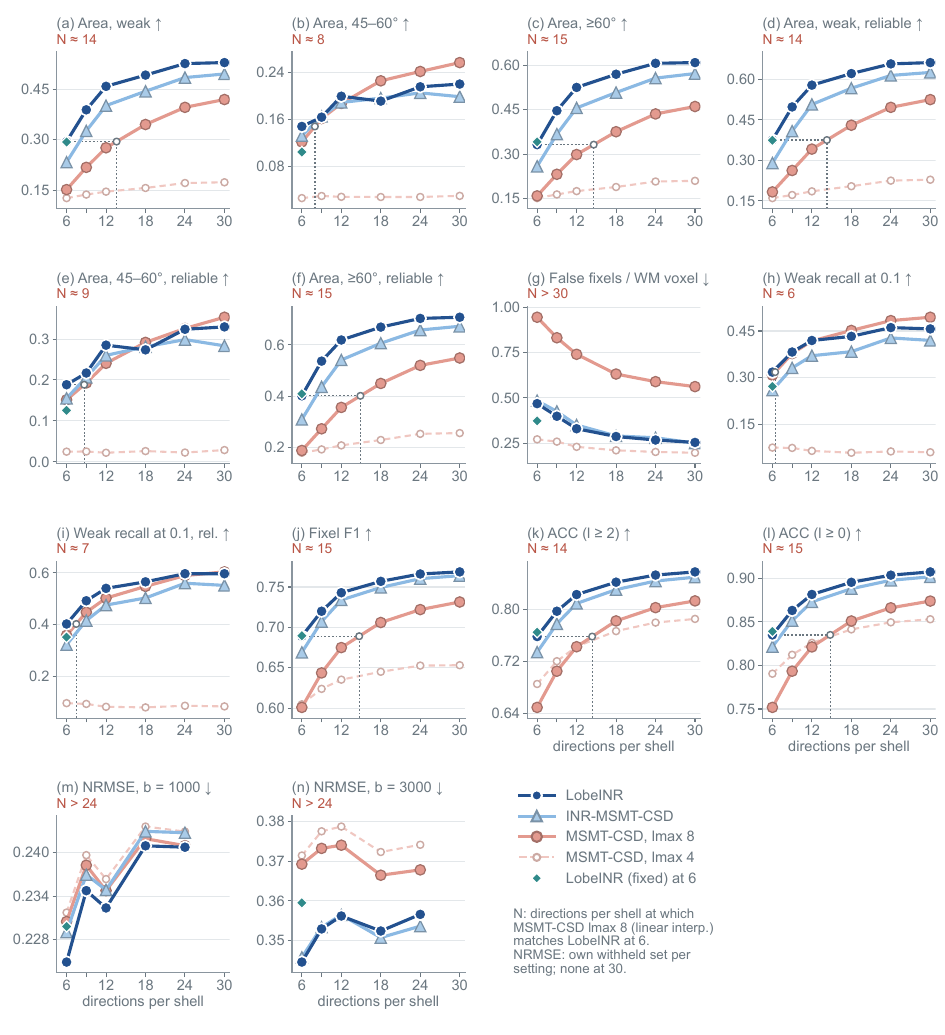}}
\end{figure}

\section{Per-bundle tractography}
\label{app:bundles}
\figureref{fig:bundles} shows mean bundle Dice by category over the ten subjects, and \figureref{fig:tracts} three bundles of one held-out subject.
\begin{figure}[!ht]
\floatconts
  {fig:bundles}
  {\caption{\textbf{\ours{} has higher bundle Dice than \inrcsd{} in every category and is close to MSMT-CSD and \nolobe{}; NeSH and SHOREPred are lowest.} Mean Dice over the bundles of each category, per subject (\nvn{nHeldoutN} held-out subjects; SP: SHOREPred, \nvn{nFullSPN}); category size in parentheses. Box: median and IQR; whiskers: most extreme subject within 1.5 IQR; small dots: subjects; white dot: mean. Bundles: the \nv{nTrackBundlesTotal} found in every subject.}}
  {\includegraphics[width=\linewidth]{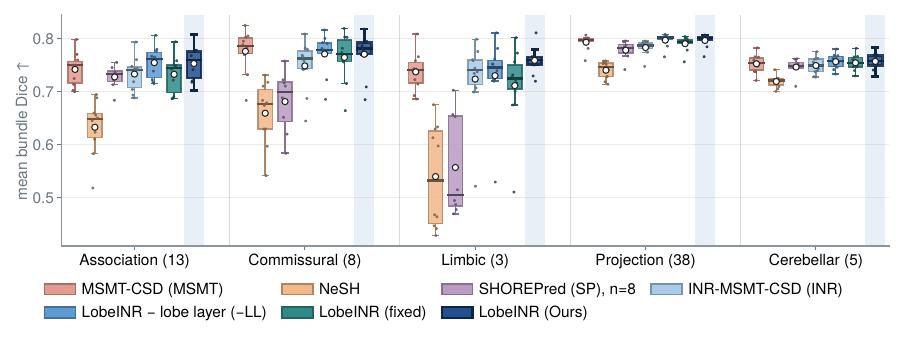}}
\end{figure}
\begin{figure}[!t]
\floatconts
  {fig:tracts}
  {\caption{\textbf{Example tracts: \ours{} and \inrcsd{} give tracts of similar Dice.} Held-out subject of \figureref{fig:qual}. Rows: left SLF (sagittal; Dice: mean over SLF I--III), left AF (sagittal) and left CST (coronal); columns: methods; streamlines colored by direction; numbers: Dice to the reference bundle.}}
  {\includegraphics[width=\linewidth]{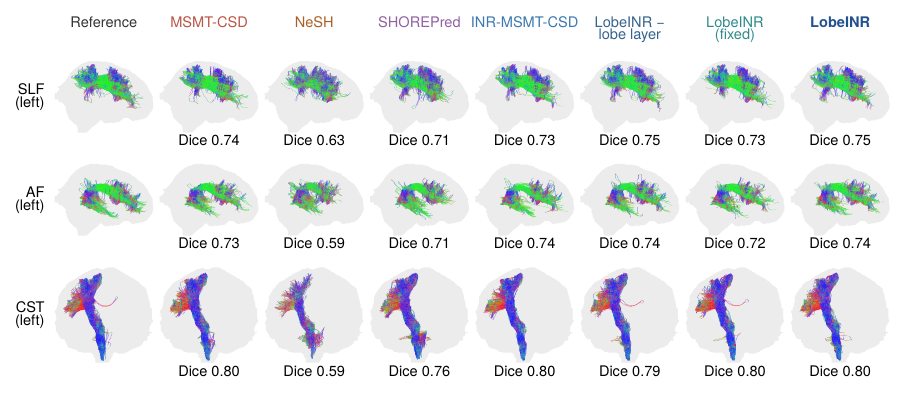}}
\end{figure}
We find that \ours{} and \inrcsd{} differed in \nv{nTrackBundlesSig} of \nv{nTrackBundlesTotal} bundles ($q<0.05$), \nvt{nTrackBundlesSigOursHigher} in favor of \ours{} and \nvt{nTrackBundlesSigINRHigher} in favor of \inrcsd{}, and mean Dice was higher for \ours{} in \nv{nTrackBundlesOursHigher} bundles (paired two-sided Wilcoxon, $n=\nvn{nHeldoutN}$, exact or with normal approximation where a subject's difference was zero, here and below; BH over the bundles).
Among the bundles that differed, the differences were largest in the mid-body of the corpus callosum (CC 4--6), the right thalamo- and striato-postcentral tracts, the left SLF I--III and the right AF; the left CST, the rostrum (CC 1) and both anterior thalamic radiations did not differ.
Over all bundles, \ours{} exceeded \oursfixed{} (\nvt{nLsnFixedDiceAllDiff}, \qv{nLsnFixedDiceAllQ}) but not \nolobe{} (\nvt{nLsnOursLLDiceAllDiff}, \qv{nLsnOursLLDiceAllQ}; BH over the three tractography metrics of this pair), so the Dice gain came with the learned-weighting formulation, not the lobe layer.
Spurious streamlines (FBC) were \nvt{nLsnOursFBC}\% for \ours{}: fewer than for MSMT-CSD (\nvt{nLsnMSMTFBC}\%, \qv{nLsnMSMTFBCQ}), NeSH (\nvt{nLsnNeSHFBC}\%, \qv{nLsnNeSHFBCQ}) and SHOREPred (\nvt{nLsnSPFBC}\%, \qv{nLsnSPFBCQ}); not significantly different for \inrcsd{} (\nvt{nLsnINRFBC}\%, \qv{nLsnINRFBCQ}) and \nolobe{} (\qv{nLsnOursLLFBCQ}); and slightly more than for \oursfixed{} (\nvt{nLsnFixedFBC}\%, \qv{nLsnFixedFBCQ}).
In short, the Dice gain over \inrcsd{} is small but broad, with fewer spurious streamlines than MSMT-CSD, NeSH and SHOREPred and about as many as \inrcsd{}.

\section{Clinical cohort: LA5c}
\label{app:la5c}
\begin{table}[!b]
\floatconts
  {tab:la5c}
  {\caption{\textbf{On LA5c, \oursfixed{} has the fewest false fixels, at slightly lower matched weak recall than CSD, and keeps the sign of every schizophrenia effect.} \nvn{nLAN} subjects, six $b=1000$ directions, mean; 38-direction reference. Better: subjects where \oursfixed{} beats CSD / \inrcsd{}. Reliable: reliable reference. Matched: at CSD's false-fixel rate. FA: CSD column is DTI. Group rows: adjusted patient--control FA difference in six regions; ratio: median method / reference effect; kept, invented: $p<0.05$ where the reference has, or has not, $p<0.05$.}}
  {\footnotesize\setlength{\tabcolsep}{3pt}
  \begin{tabular}{lcccc}
  \toprule
  & CSD (DTI) & \inrcsd{} & \oursfixed{} & Better \\
  \midrule
  False fixels / WM voxel $\downarrow$ & \nvt{nLAFalseCSD} & \nvt{nLAFalseINR} & \nvt{nLAFalseOurs} & \nv{nLAFalseFewerCSDCount} / \nv{nLAFalseFewerINRCount} \\
  False fixels, reliable $\downarrow$ & \nvt{nLAFalseConsCSD} & \nvt{nLAFalseConsINR} & \nvt{nLAFalseConsOurs} & \nv{nLAFalseConsFewerCSDCount} / \nv{nLAFalseConsFewerINRCount} \\
  Weak recall, reliable, default threshold & \nvt{nLAWeakConsCSD} & \nvt{nLAWeakConsINR} & \nvt{nLAWeakConsOurs} & \nv{nLAWeakConsHigherCSDCount} / \nv{nLAWeakConsHigherINRCount} \\
  Matched weak recall, reliable & \nvt{nLAWeakMatchedCSD} & -- & \nvt{nLAWeakMatchedOurs} & \nv{nLAWeakMatchedHigherCount} / -- \\
  WM FA error $\downarrow$ & \nvt{nLAFAerrDTI} & \nvt{nLAFAerrINR} & \nvt{nLAFAerrOurs} & \nv{nLAFAerrLowerDTICount} / \nv{nLAFAerrLowerINRCount} \\
  ACC ($l\ge2$) & \nvt{nLAACCCSD} & \nvt{nLAACCINR} & \nvt{nLAACCOurs} & \nv{nLAACCHigherCSDCount} / \nv{nLAACCHigherINRCount} \\
  \midrule
  SCHZ (\nvn{nLASchzN} vs.\ \nvn{nLAConN}): same sign; ratio & \nv{nLASchzSameSignDTI}/\nv{nLARegions}; \nvt{nLASchzMedianRatioDTI} & \nv{nLASchzSameSignINR}/\nv{nLARegions}; \nvt{nLASchzMedianRatioINR} & \nv{nLASchzSameSignOurs}/\nv{nLARegions}; \nvt{nLASchzMedianRatioOurs} & \\
  \quad kept / invented (reference: \nv{nLASchzRefSigCount}) & \nv{nLASchzKeptDTI} / \nv{nLASchzInventedDTI} & \nv{nLASchzKeptINR} / \nv{nLASchzInventedINR} & \nv{nLASchzKeptOurs} / \nv{nLASchzInventedOurs} & \\
  BP (\nvn{nLABpN} vs.\ \nvn{nLAConN}): same sign; ratio & \nv{nLABpSameSignDTI}/\nv{nLARegions}; \nvt{nLABpMedianRatioDTI} & \nv{nLABpSameSignINR}/\nv{nLARegions}; \nvt{nLABpMedianRatioINR} & \nv{nLABpSameSignOurs}/\nv{nLARegions}; \nvt{nLABpMedianRatioOurs} & \\
  \quad kept / invented (reference: \nv{nLABpRefSigCount}) & \nv{nLABpKeptDTI} / \nv{nLABpInventedDTI} & \nv{nLABpKeptINR} / \nv{nLABpInventedINR} & \nv{nLABpKeptOurs} / \nv{nLABpInventedOurs} & \\
  ADHD (\nvn{nLAAdhdN} vs.\ \nvn{nLAConN}): same sign; ratio & \nv{nLAAdhdSameSignDTI}/\nv{nLARegions}; \nvt{nLAAdhdMedianRatioDTI} & \nv{nLAAdhdSameSignINR}/\nv{nLARegions}; \nvt{nLAAdhdMedianRatioINR} & \nv{nLAAdhdSameSignOurs}/\nv{nLARegions}; \nvt{nLAAdhdMedianRatioOurs} & \\
  \quad kept / invented (reference: \nv{nLAAdhdRefSigCount}) & \nv{nLAAdhdKeptDTI} / \nv{nLAAdhdInventedDTI} & \nv{nLAAdhdKeptINR} / \nv{nLAAdhdInventedINR} & \nv{nLAAdhdKeptOurs} / \nv{nLAAdhdInventedOurs} & \\
  \bottomrule
  \end{tabular}}
\end{table}
To test whether the false-fixel result and group differences carry over to a clinical acquisition, we used the LA5c study (OpenNeuro ds000030) \cite{poldrack2016la5c}: all \nvn{nLAN} participants, on either of its two scanners, whose 64-direction $b=1000$ scan is complete (65 volumes), covers the whole brain (60 slices) and is not flagged for ghosting in the dataset (\nvn{nLAConN} controls, \nvn{nLASchzN} with schizophrenia, \nvn{nLABpN} with bipolar disorder, \nvn{nLAAdhdN} with ADHD; \nvn{nLAScanAN} and \nvn{nLAScanBN} per scanner).
The input is the $b{=}0$ volume plus six fitted and two validation directions (the first eight of a farthest-point ordering of all 64 directions), without denoising; the reference uses directions 27--64 of that ordering and is never used in training (directions 9--26 are left out so that the same reference stays unseen for the 12- and 24-direction inputs), and each method predicts the 46 input and reference directions.
Input and reference are preprocessed separately (Gibbs-ringing removal, eddy with outlier replacement, N4 bias correction); there is no susceptibility-distortion correction, since LA5c has no reverse phase-encoded $b{=}0$, and only the reference is MP-PCA denoised.
The reference is two-tissue CSD and DTI on the 38 reference directions; WM is reference FA $>0.2$.
\oursfixed{} uses fixed weighting (\sectionref{sec:method}) and the hyperparameters of the HCP $b=1000$ setting, with the number of epochs scaled so that training takes as many steps as on HCP; \inrcsd{} keeps its HCP $b=1000$ settings, without this scaling.
Baselines are six-direction DTI (FA only), two-tissue CSD (CSD in this section) and \inrcsd{}; fixels use the refit readout as for HCP, and the paired Wilcoxon tests here are uncorrected and kept separate from the HCP tests.
The reliable reference keeps the reference fixels reproduced by both disjoint 19-direction halves of the 38 reference directions.

\tableref{tab:la5c} and \figureref{fig:la5c_claims} give the per-subject false fixels (\figureref{fig:la5c_claims}a), WM FA error (b) and ACC (c).
First, \oursfixed{} had the fewest false fixels per WM voxel (fewer than CSD in \nvn{nLAFalseFewerCSDCount} and than \inrcsd{} in \nvn{nLAFalseFewerINRCount} of \nvn{nLAN} subjects; $p\nLAFalseP$), with the same pattern on each scanner (\nvn{nLAScanAFalseFewerCSDCount} of \nvn{nLAScanAN}; \nvn{nLAScanBFalseFewerCSDCount} of \nvn{nLAScanBN} against CSD).
Second, its weak second-fiber recall was the lowest at the default threshold, and at the false-fixel rate of CSD it was slightly lower than that of CSD (\nvt{nLAWeakMatchedOurs} vs.\ \nvt{nLAWeakMatchedCSD}, \pv{nLAWeakMatchedP}).
We do not compare at the rate of \inrcsd{}, which lies outside the threshold sweep of \oursfixed{} in \nvn{nLAINRRateOutOfRangeCount} of \nvn{nLAN} subjects.
Third, its WM FA error was much lower than that of six-direction DTI and slightly higher than that of \inrcsd{}; FA was biased high by \nvt{nLAFABiasOurs} (DTI \nvt{nLAFABiasDTI}, \inrcsd{} \nvt{nLAFABiasINR}).
The false-fixel reduction seen on one HCP shell thus holds on clinical data, at a small cost in weak recall.

For patient--control FA differences in six JHU white-matter regions \cite{mori2008jhu} we fit ordinary least squares with age, sex and scanner ($d$: group coefficient over residual SD; Freedman--Lane permutation $p$ \cite{freedman1983perm,winkler2014perm}, 5000 permutations; Benjamini--Hochberg FDR over the six regions; \figureref{fig:la5c}b).
For schizophrenia the reference had two effects at $p<0.05$ (ALIC, ACR; ACR also at \qv{nLASchzACRRefQ}); every method kept ACR at $p\le\nvt{nLASchzACRMaxP}$ but not after FDR ($q\ge\nvt{nLASchzACRMinQ}$), and lost ALIC (\oursfixed{} closest, $d=\nvt{nLASchzALICOursD}$ vs.\ $\nvt{nLASchzALICRefD}$).
For bipolar disorder the reference had one small effect (CC body, $d=\nvt{nLABpCCBodyRefD}$, \pv{nLABpCCBodyRefP}, \qv{nLABpCCBodyRefQ}), which every method lost (effect ratio for this region \nvt{nLABpCCBodyRatioMin}--\nvt{nLABpCCBodyRatioMax}; median over the six regions \nvt{nLABpMedianRatioMin}--\nvt{nLABpMedianRatioMax}).
Re-running all \nvn{nLABpDirN} bipolar and control subjects from 12 or 24 input directions recovered this effect for every method ($d=\nvt{nLABpTwelveCCBodyDFrom}$ to $\nvt{nLABpTwelveCCBodyDTo}$ at 12 and $\nvt{nLABpTwentyFourCCBodyDFrom}$ to $\nvt{nLABpTwentyFourCCBodyDTo}$ at 24 directions vs.\ $\nvt{nLABpTwelveCCBodyRefD}$ and $\nvt{nLABpTwentyFourCCBodyRefD}$ for the reference in these runs), so the loss at six directions reflects the direction budget, not the method.
For ADHD the reference had none (largest: fornix, $d=\nvt{nLAAdhdFornixRefD}$, \pv{nLAAdhdFornixRefP}); DTI and \oursfixed{} crossed $p<0.05$ there in the same direction ($p=\nvt{nLAAdhdFornixDTIP}$, $\nvt{nLAAdhdFornixOursP}$), and nothing survived FDR.
Without adjustment, every method kept all six schizophrenia effects.
Per-subject errors differed between groups only in shifts shared by all three methods (adjusted; bipolar: \nvt{nLABpFalseShiftMin}--\nvt{nLABpFalseShiftMax}\% more false fixels; ADHD: \nvt{nLAAdhdFAerrShiftMin}--\nvt{nLAAdhdFAerrShiftMax}\% lower WM FA error), not for \oursfixed{} alone.
These results suggest that six directions keep the direction of the schizophrenia--control difference but attenuate subtle effects, for every method.

Diagnosis is confounded with scanner, age and sex, which adjustment cannot fully separate: the \nvn{nLAScanBN}-subject scanner holds \nvt{nLAConScanBPct}\% of controls but only \nvt{nLAPatScanBPctMin}--\nvt{nLAPatScanBPctMax}\% of each patient group, including only \nvn{nLASchzScanBN} subjects with schizophrenia, and its reference shows no schizophrenia effect.
The $b=1000$ reference is noisy (one 19-direction half scored against the other gives \nvt{nLAHalvesFalse} false fixels per WM voxel), so small effects lie near its own noise floor; FDR runs over the six regions within each diagnosis and method, not across them, and there are three baselines and no clinical covariates.

\begin{figure}[!tb]
\floatconts
  {fig:la5c_claims}
  {\caption{\textbf{\oursfixed{} has fewer false fixels than CSD and \inrcsd{} in almost every subject, and much lower FA error than six-direction DTI.} \nvn{nLAN} subjects; dots: subjects, gray lines pair them; box: median and IQR. CSD: two-tissue CSD; INR: \inrcsd{}. (a) False fixels per WM voxel, (b) WM FA error (CSD column: DTI), (c) ACC ($l\ge2$).}}
  {\includegraphics[width=\linewidth]{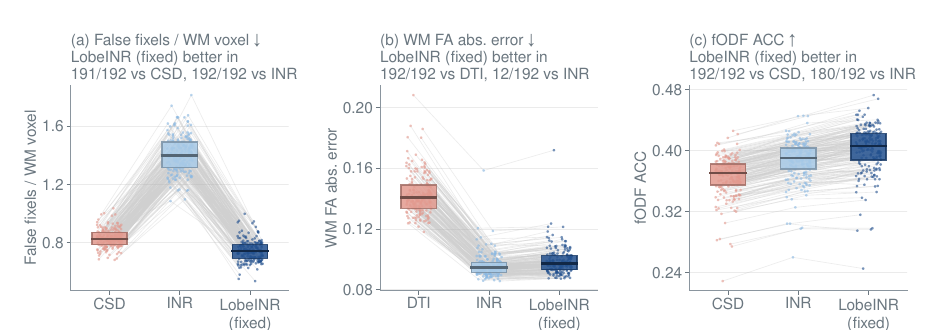}}
\end{figure}

\FloatBarrier
\section{All metrics}
\label{app:full}
\tableref{tab:full} lists every metric of the three-shell setting.
\begin{sidewaystable}
\floatconts
  {tab:full}
  {\caption{\textbf{\ours{} beats NeSH and \inrcsd{} on every signal, scalar, fODF and fixel metric, except false fixels at the default threshold against \inrcsd{}.} Held-out subjects ($n=\nvn{nHeldoutN}$; SHOREPred $n=\nvn{nFullSPN}$), six directions per shell, mean $\pm$ SD; recall at threshold 0.1 (frontier areas: \figureref{fig:quant}g, h); $\downarrow$: lower is better. $^\ast$: differs from \ours{}, BH $q<0.05$ per evaluation level (SHOREPred: own family; \nolobe{}: not starred, ablation tests in \sectionref{sec:ablation}). $^\dagger$: supervised. $^\S$: corticospinal tract, corpus callosum, superior longitudinal and arcuate fasciculi.}}
  {{\resizebox{\textheight}{!}{\footnotesize\setlength{\tabcolsep}{1.6pt}\renewcommand{\arraystretch}{0.95}%
  \begin{tabular}{llccccccc}
  \toprule
  Level & Metric & MSMT-CSD & NeSH & SHOREPred$^\dagger$ ($n=\nvn{nFullSPN}$) & \inrcsd{} & \oursfixed{} & \nolobe{} & \ours{} \\
  \midrule
  \multirow{4}{*}{Signal} & NRMSE $b{=}1000$ $\downarrow$ & \nv{nLsnMSMTNRMSEbOne} & \nv{nLsnNeSHNRMSEbOne} & \nv{nLsnSPNRMSEbOne} & \nv{nLsnINRNRMSEbOne} & \nv{nLsnFixedNRMSEbOne} & \nv{nLsnOursLLNRMSEbOne} & \nv{nLsnOursNRMSEbOne} \\
   & NRMSE $b{=}2000$ $\downarrow$ & \nv{nLsnMSMTNRMSEbTwo} & \nv{nLsnNeSHNRMSEbTwo} & \nv{nLsnSPNRMSEbTwo} & \nv{nLsnINRNRMSEbTwo} & \nv{nLsnFixedNRMSEbTwo} & \nv{nLsnOursLLNRMSEbTwo} & \nv{nLsnOursNRMSEbTwo} \\
   & NRMSE $b{=}3000$ $\downarrow$ & \nv{nLsnMSMTNRMSEbThree} & \nv{nLsnNeSHNRMSEbThree} & \nv{nLsnSPNRMSEbThree} & \nv{nLsnINRNRMSEbThree} & \nv{nLsnFixedNRMSEbThree} & \nv{nLsnOursLLNRMSEbThree} & \nv{nLsnOursNRMSEbThree} \\
   & SSIM (mean of shells) & \nv{nLsnMSMTSSIM} & \nv{nLsnNeSHSSIM} & \nv{nLsnSPSSIM} & \nv{nLsnINRSSIM} & \nv{nLsnFixedSSIM} & \nv{nLsnOursLLSSIM} & \nv{nLsnOursSSIM} \\
  \midrule
  \multirow{4}{*}{Scalar} & FA error $\downarrow$ & \nv{nLsnMSMTFAerr} & \nv{nLsnNeSHFAerr} & \nv{nLsnSPFAerr} & \nv{nLsnINRFAerr} & \nv{nLsnFixedFAerr} & \nv{nLsnOursLLFAerr} & \nv{nLsnOursFAerr} \\
   & MD error ($10^{-3}$\,mm$^2$/s) $\downarrow$ & \nv{nLsnMSMTMDerr} & \nv{nLsnNeSHMDerr} & \nv{nLsnSPMDerr} & \nv{nLsnINRMDerr} & \nv{nLsnFixedMDerr} & \nv{nLsnOursLLMDerr} & \nv{nLsnOursMDerr} \\
   & GM fraction error $\downarrow$ & \nv{nLsnMSMTGMfrac} & \nv{nLsnNeSHGMfrac} & \nv{nLsnSPGMfrac} & \nv{nLsnINRGMfrac} & \nv{nLsnFixedGMfrac} & \nv{nLsnOursLLGMfrac} & \nv{nLsnOursGMfrac} \\
   & CSF fraction error $\downarrow$ & \nv{nLsnMSMTCSFfrac} & \nv{nLsnNeSHCSFfrac} & \nv{nLsnSPCSFfrac} & \nv{nLsnINRCSFfrac} & \nv{nLsnFixedCSFfrac} & \nv{nLsnOursLLCSFfrac} & \nv{nLsnOursCSFfrac} \\
  \midrule
  \multirow{2}{*}{fODF} & ACC, $l\ge0$ & \nv{nLsnMSMTACCzero} & \nv{nLsnNeSHACCzero} & \nv{nLsnSPACCzero} & \nv{nLsnINRACCzero} & \nv{nLsnFixedACCzero} & \nv{nLsnOursLLACCzero} & \nv{nLsnOursACCzero} \\
   & ACC, $l\ge2$ & \nv{nLsnMSMTACCtwo} & \nv{nLsnNeSHACCtwo} & \nv{nLsnSPACCtwo} & \nv{nLsnINRACCtwo} & \nv{nLsnFixedACCtwo} & \nv{nLsnOursLLACCtwo} & \nv{nLsnOursACCtwo} \\
  \midrule
  \multirow{6}{*}{Fixel} & F1 & \nv{nLsnMSMTFone} & \nv{nLsnNeSHFone} & \nv{nLsnSPFone} & \nv{nLsnINRFone} & \nv{nLsnFixedFone} & \nv{nLsnOursLLFone} & \nv{nLsnOursFone} \\
   & False fixels / WM voxel $\downarrow$ & \nv{nLsnMSMTFalse} & \nv{nLsnNeSHFalse} & \nv{nLsnSPFalse} & \nv{nLsnINRFalse} & \nv{nLsnFixedFalse} & \nv{nLsnOursLLFalse} & \nv{nLsnOursFalse} \\
   & Second-fiber recall, all & \nv{nLsnMSMTRecAll} & \nv{nLsnNeSHRecAll} & \nv{nLsnSPRecAll} & \nv{nLsnINRRecAll} & \nv{nLsnFixedRecAll} & \nv{nLsnOursLLRecAll} & \nv{nLsnOursRecAll} \\
   & Second-fiber recall, weak & \nv{nLsnMSMTRecWeak} & \nv{nLsnNeSHRecWeak} & \nv{nLsnSPRecWeak} & \nv{nLsnINRRecWeak} & \nv{nLsnFixedRecWeak} & \nv{nLsnOursLLRecWeak} & \nv{nLsnOursRecWeak} \\
   & Angular error ($^\circ$) $\downarrow$ & \nv{nLsnMSMTAngErr} & \nv{nLsnNeSHAngErr} & \nv{nLsnSPAngErr} & \nv{nLsnINRAngErr} & \nv{nLsnFixedAngErr} & \nv{nLsnOursLLAngErr} & \nv{nLsnOursAngErr} \\
   & AFD error $\downarrow$ & \nv{nLsnMSMTAFDerr} & \nv{nLsnNeSHAFDerr} & \nv{nLsnSPAFDerr} & \nv{nLsnINRAFDerr} & \nv{nLsnFixedAFDerr} & \nv{nLsnOursLLAFDerr} & \nv{nLsnOursAFDerr} \\
  \midrule
  \multirow{3}{*}{Tracts} & Bundle Dice (all) & \nv{nLsnMSMTDiceAll} & \nv{nLsnNeSHDiceAll} & \nv{nLsnSPDiceAll} & \nv{nLsnINRDiceAll} & \nv{nLsnFixedDiceAll} & \nv{nLsnOursLLDiceAll} & \nv{nLsnOursDiceAll} \\
   & Bundle Dice (CST, CC, SLF, AF$^\S$) & \nv{nLsnMSMTDiceFocus} & \nv{nLsnNeSHDiceFocus} & \nv{nLsnSPDiceFocus} & \nv{nLsnINRDiceFocus} & \nv{nLsnFixedDiceFocus} & \nv{nLsnOursLLDiceFocus} & \nv{nLsnOursDiceFocus} \\
   & Spurious streamlines, FBC (\%) $\downarrow$ & \nv{nLsnMSMTFBC} & \nv{nLsnNeSHFBC} & \nv{nLsnSPFBC} & \nv{nLsnINRFBC} & \nv{nLsnFixedFBC} & \nv{nLsnOursLLFBC} & \nv{nLsnOursFBC} \\
  \bottomrule
  \end{tabular}}}}
\end{sidewaystable}

\end{document}